\documentclass[pdflatex,sn-vancouver,Numbered]{sn-jnl}
\usepackage{graphicx}%
\usepackage{multirow}%
\usepackage{amsmath,amssymb,amsfonts}%
\usepackage{amsthm}%
\usepackage{mathrsfs}%
\usepackage[title]{appendix}%
\usepackage{xcolor}%
\usepackage{textcomp}%
\usepackage{manyfoot}%
\usepackage{booktabs}%
\usepackage{array}%
\usepackage{pifont}%
\usepackage{subcaption}%
\usepackage{url}%
\newcommand{\figfile}[2][\linewidth]{%
  \IfFileExists{figures/#2.pdf}{\includegraphics[width=#1]{figures/#2}}{%
  \IfFileExists{figures/#2.png}{\includegraphics[width=#1]{figures/#2}}{%
  \fbox{\parbox[c]{\dimexpr#1-2\fboxsep-2\fboxrule\relax}{\centering
    \vspace*{1.6cm}{\scriptsize\path{figures/#2}}\vspace*{1.6cm}}}}}}

\newcommand{\Rmin}{\overline{\mathbb{R}}_{\min,+}}
\newcommand{\Rmax}{\overline{\mathbb{R}}_{\max,+}}
\newcommand{\dHp}{\Delta H'}
\newcommand{\Mp}{M'}
\newcommand{\VIp}{\mathit{VI}'}
\newcommand{\Ip}{I'}
\newcommand{\Kphi}{\mathbb{K}_\varphi}
\newcommand{\Bphi}{\mathfrak{B}(\mathbb{K}_\varphi)}
\newcommand{\up}{^{\uparrow}}
\newcommand{\down}{^{\downarrow}}
\newcommand{\celegans}{\textit{C.~elegans}}
\newcommand{\cmark}{\ding{51}}

\input{Galois_connections}
\input{maxplus_minplus}

\begin{document}

\title[Entropy triangles and concept lattices of the \textit{C. elegans} sensorium]{A systems-level perspective on \textit{C.~elegans}' sensorium through entropy triangles and concept lattices}

\author*[1]{\fnm{Emma} \sur{Reyner-Fuentes}}\email{emma.reyner@uc3m.es}
\author[1]{\fnm{Carmen} \sur{Pel\'aez-Moreno}}\email{carmen@tsc.uc3m.es}
\author[2]{\fnm{Francisco J.} \sur{Valverde-Albacete}}\email{francisco.valverde@urjc.es}

\affil*[1]{\orgdiv{Department of Signal Theory and Communications}, \orgname{University Carlos III de Madrid}, \orgaddress{\city{Legan\'es}, \state{Madrid}, \country{Spain}}}
\affil[2]{\orgdiv{Department of Signal Theory and Communications and Telematic Systems and Computation}, \orgname{University Rey Juan Carlos}, \orgaddress{\city{Fuenlabrada}, \state{Madrid}, \country{Spain}}}

%% Abstract (structured, max. 350 words, no citations) and keywords
%% Part of main.tex, included with \input.

\abstract{\textbf{Background:} The chemosensory system of \textit{Caenorhabditis elegans} represents a large chemical environment with eleven pairs of sensory neurons whose responses are graded, distributed and dependent on stimulus intensity. How this representation is organized as a whole is not fully understood. Answering this requires system-level methods that keep the identity of each stimulus and neuron across all response strengths.

\textbf{Results:} We introduce CLasIC (Concept Lattices as Information Channels), a neuro-symbolic framework that reads each concept lattice obtained with \KFCA (\KFCAabb) as an information channel from odorants to neurons. Sweeping the threshold of existence $\varphi$ turns a graded odorant--neuron matrix into trajectories through four entropy triangles, which quantify how information is stored and transmitted at each activation level, while the lattices give the qualitative counterpart: which odorants and neurons produce each configuration and how they relate. To separate data from method, we compare the trajectories with random contexts, which reveal the limits imposed by the lattice closure, and with margin-preserving randomizations that keep neuronal specificity, odorant sparsity or both. Applied to calcium recordings of 23 odorants at three concentrations, the trajectories classify the neurons by the breadth and polarity of their tuning, and show that, on both sides of the channel, the informational structure is set mainly by neuronal specificity. As a consequence, the sensorium uses far fewer odorant--neuron configurations than random contexts of the same density, making it redundant and reproducible across virtual individuals. No single activation level distinguishes all odorants, but the distinctions change across levels, so the graded responses resolve the complete panel. Departures from the margin-preserving contexts single out the lattices where specific odorant--neuron pairings matter most. The sensorium follows the same informational path at the three concentrations, and inhibition, centred on AWC, provides a coarse, concentration-independent signal of odorant presence.

\textbf{Conclusions:} Entropy-triangle trajectories and concept lattices are complementary representations of graded sensory data: the former locate where the information structure changes, and the latter explain the change in terms of identified odorants and neurons. CLasIC thus offers a reproducible, explainable route from graded neural responses to testable hypotheses, applicable to other graded relational data.}


\maketitle

%% Background
%% Part of main.tex, included with \input.

\section{Background}\label{sec:background}

A fundamental problem in sensory neuroscience is how nervous systems organize stimulus information to guide behaviour. Following general principles of Information Theory (IT) applied to neural signals~\cite{dayan2005}, such representations can be regarded as source encodings that balance redundancy and information transmission~\cite{stone2018}: uncontrolled redundancy is wasteful, whereas controlled redundancy provides robustness against noisy or incomplete input. F\"oldi\'ak distinguished three descriptive properties of distributed representations~\cite{foldiak2009}: the \emph{specificity} of each neuron, that is, how selectively it responds across stimuli; the \emph{sparseness} of the code, that is, how many neurons take part in the representation of each stimulus; and \emph{semantic explicitness}, which describes whether the codewords are related to meaningful properties of the items they represent.

Olfaction makes this problem especially challenging, because chemical environments vary simultaneously in identity, intensity and behavioural relevance, while the neural resources available to represent them are limited. \textit{Caenorhabditis elegans} offers a particularly tractable setting in which to study it. Its chemosensory periphery consists of a handful of identified, bilaterally paired amphid neurons that collectively discriminate a much larger chemical environment~\cite{bargmann2006,ferkey2021}. Individual neurons respond to several compounds, individual compounds recruit several neurons, and response magnitude and polarity depend on stimulus identity and concentration~\cite{chalasani2010,kato2014,taniguchi2014,yoshida2012}. The resulting representation is distributed and many-to-many rather than organized as a one-stimulus--one-neuron code.

Multineuronal imaging with identified neurons has made this organization directly observable~\cite{yemini2021,lin2023}, but most of what is known about it comes from experiments that fix one of its two sides~\cite{lin2023}. Many studies follow a single neuron across several odorants or concentrations, such as AWA and its responses to diacetyl~\cite{larsch2013} or AWC and its odour-evoked dynamics~\cite{chalasani2010,kato2014}. Others record many neurons, up to the whole brain, in response to one or a handful of stimuli~\cite{gordus2015,yemini2021}, and even comprehensive functional maps of the sensory system have been assembled from neurons imaged one at a time~\cite{zaslaver2015}. Lin et al.\ recorded simultaneously the eleven pairs of amphid chemosensory neurons while presenting 23 volatile odorants at several concentrations, and found heterogeneous tuning, with broadly and narrowly tuned neurons, dose dependence and high-dimensional population representations~\cite{lin2023}. Together with proposals such as hierarchical sparse coding~\cite{zaslaver2015} and the contribution of response dynamics to discrimination~\cite{bokman2024}, these results describe how individual neurons and the population respond, but not how the odorant--neuron relation is organized as a whole: which groups of odorants share which groups of neurons, how these groups are nested within one another, and how this organization changes with the strength of the response. Answering these questions requires analysing both sides of the relation at once and across all levels of activation.

The analyses commonly applied to population recordings do not provide this account. Tuning curves, dose--response fits and measures of tuning breadth or sparseness describe one neuron, or one stimulus, at a time~\cite{zaslaver2015,lin2023}. Decoders quantify how well odorants can be told apart and, through virtual knockouts, how much each neuron contributes to the discrimination~\cite{lin2023,how2021}, but not which groups of odorants and neurons underlie each distinction. Embeddings such as Principal Component Analysis (PCA)~\cite{kato2015,lin2023} or Uniform Manifold Approximation and Projection (UMAP)~\cite{mcinnes2018umap,lin2023} provide geometric views of the population in which the identified neurons are replaced by latent coordinates. In all of them, the odorant--neuron relation is summarized by amplitudes, distances, correlations or axes, so its overlapping, many-to-many structure, that is, which odorants share which neurons and which neurons always respond together, is not represented explicitly; moreover, response strength enters either as a continuous amplitude or through a single threshold, so how the relation reorganizes across levels of activation is not followed. Formal Concept Analysis (FCA)~\cite{wille1999,ganter1999} addresses the first of these limitations, and its graded extension, \KFCA (\KFCAabb)~\cite{valverde2016,valverde2018kfca}, the second. Applied to an odorant--neuron relation, FCA extracts every maximal group of odorants that share a group of neurons, keeps the identity of both, and orders these groups in a concept lattice that makes the hierarchical organization explicit: how they are nested and which neuronal responses imply others, without reducing or discarding any variable. FCA has also been used in neuroscience to describe the semantic structure of neural responses, both in the spiking activity of macaque visual cortex~\cite{endres2008,endres2009} and in fMRI-derived representations~\cite{endres2013}.

Because calcium responses are graded rather than binary, several extensions of FCA to valued relations have been proposed~\cite{belohlavek1999,burusco1994,valverde2006}. \KFCAabb explores a graded relation over the idempotent semifields $\Rmin$ and $\Rmax$ through a \emph{threshold of existence} $\varphi$, yielding a family of binary contexts and concept lattices in which response strength becomes an explicit dimension of the analysis~\cite{valverde2018kfca}. \KFCAabb thus provides a language for qualitatively describing relational organization, but not by itself for quantifying how much information is realized, shared or transmitted through it.

IT~\cite{shannon1948} offers a complementary perspective. In neuroscience, it is used to quantify how much information neural responses carry about stimuli without assuming how that information is encoded~\cite{timme2018,panzeri2022}. At the population level, the central question is how this information is distributed among neurons: whether they carry it independently, redundantly or synergistically~\cite{schneidman2003,panzeri2022,luppi2024}. Multivariate extensions of mutual information, such as the O- and S-information~\cite{rosas2019}, and partial information decompositions~\cite{williams2010,newman2022,luppi2024} have been developed to answer this question. Applied to whole-brain data, for instance, they show that redundant information predominates in sensorimotor regions of the human brain and synergistic information in associative ones~\cite{luppi2022}. In \celegans{}, information-theoretic analyses have quantified redundancy and synergy among food-sensing neurons~\cite{diana2017}, followed information about salt concentration through a model of the klinotaxis circuit~\cite{izquierdo2015}, and characterized brain-wide activity across anaesthesia and recovery with multivariate entropy measures~\cite{chang2023}. These studies focus on particular signals, small groups of neurons or temporal relations, and summarize dependence with one or a few scalar quantities. The question posed here is different: both the stimulus and the neuronal domains are multivariate, and the aim is to describe at once how information is distributed within each domain and how much of it passes from one to the other, at every level of activation.

Entropy triangles were designed for this kind of description. They rest on entropy balance equations: the maximum entropy that a set of variables could have is split into non-negative components that add up to it, so that, once normalized, each system becomes a point in a ternary (de Finetti) diagram, and systems of different sizes can be compared on the same plot. The first entropy triangle described the channel between the true and the predicted classes of a classifier, balancing the divergence of the marginal distributions from uniformity, the mutual information between input and output, and the remaining conditional entropy~\cite{valverde2010}. The Source Multivariate Entropy Triangle (SMET) extended this balance to a set of variables: the entropy of each variable is split into its divergence from uniformity, the information it shares with the other variables, and the information that is privative to it~\cite{valverde2017}. %Summed over the variables, the shared component equals the S-information, the sum of the total and dual total correlations~\cite{rosas2019}, so the SMET places a multivariate source on the axis between redundancy and specificity that is central to population coding. 
The Channel Multivariate Entropy Triangle (CMET) applies the same balance to a channel between two sets of variables, and its split form separates the information transmitted from the source side from the information received on the destination side~\cite{valverde2018cmet}.

\begin{figure}[h]
\centering
\includegraphics[width=\linewidth]{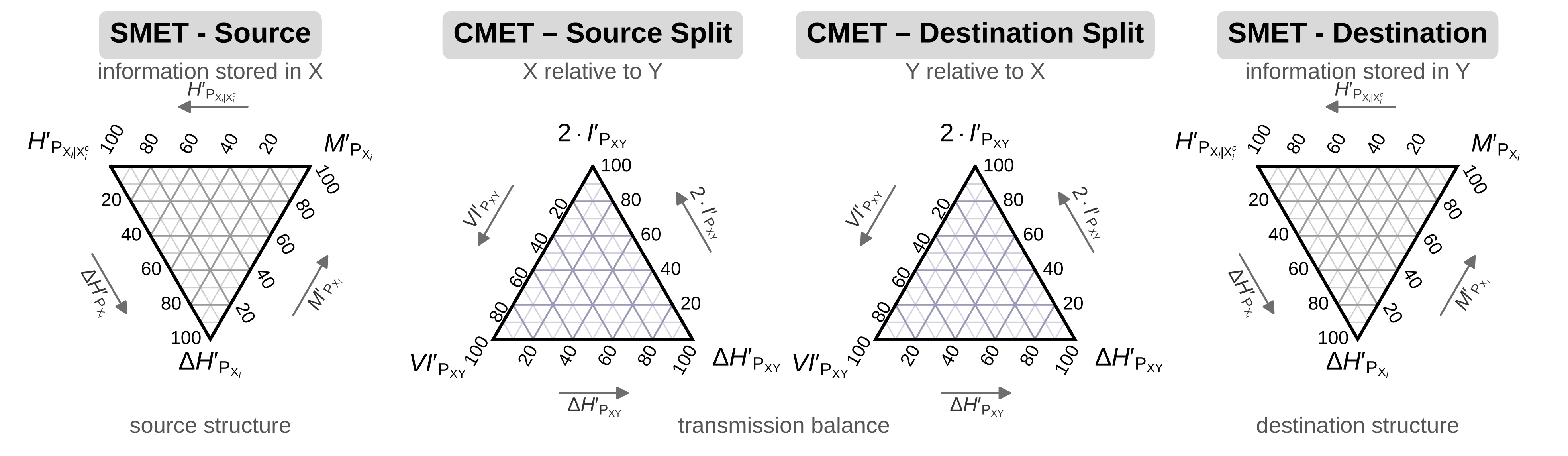}
\caption{The four entropy-triangle views used to characterize the odorant--neuron system. From left to right: SMET of the source (odorants), source and destination splits of the CMET of the channel from odorants to neurons, and SMET of the destination (neurons). The SMETs describe the information stored within each space; the split CMETs describe the information transmitted from odorants to neurons.}\label{fig:scheme}
\end{figure}

Applied to concept lattices, these two triangles provide four complementary views of the odorant--neuron relation, summarized in Fig.~\ref{fig:scheme}. Read from left to right, the first, downward triangle is the SMET of the source $X$, the odorant space, and measures how information is stored among odorants. The two upward triangles are the split CMET of the channel from $X$ to $Y$: the source split describes how the odorant information is transmitted, and the destination split how it is received in the neuronal space. The last, downward triangle is the SMET of the destination $Y$, and measures how information is organized among neurons. Reading guides for both triangles are given in Additional file~1, Section~S1. Transforming graded neural responses into explicit relational structures, and these into information-theoretic summaries, follows the representational logic of neuro-symbolic analysis~\cite{garcez2009}.

Our previous work brought these two lines together for the \celegans{} olfactory sensorium. We showed that \KFCAabb{} uncovers biologically interpretable organization in the odorant--neuron relation, with $\Rmin$ and $\Rmax$ capturing excitatory and inhibitory structure, respectively~\cite{reyner2024concepts,reyner2025ijcnn,reyner2026nn}. We then applied entropy triangles directly to the formal contexts of the odorant--neuron relation~\cite{reyner2025concepts}, and made a first attempt to delimit the regions of the triangles that concept lattices can reach~\cite{reyner2026concepts}. That first characterization, however, was computed on a single maximal chain of each lattice rather than on all its concepts; the present work replaces it with one based on the complete lattices. Beyond this, two questions remained open. First, since the information-theoretic quantities are computed from the concepts and not from the responses, the structure that the closure imposes on any concept lattice has to be told apart from the structure contributed by the data. Second, the data shape the triangles at several levels: through the tuning of each neuron, that is, how many odorants activate it; through how many neurons each odorant recruits; and through which odorants activate which neurons. These levels correspond to F\"oldi\'ak's specificity, sparseness and semantic explicitness, and are therefore properties of the sensorium itself. %\celegans{} represents its chemical environment with only eleven pairs of neurons, many of them broadly tuned, and this economy of means imposes extensive redundancy on the representation, which can organize the stimuli very differently from a random relation of the same size and density. 
Separating the contribution of the closure from those of neuronal tuning, odorant recruitment and the specific pairing of odorants and neurons is therefore what allows each feature of the trajectories to be attributed to a property of the sensory system.

In this paper we address both questions. Our contribution is fourfold. First, we formalize CLasIC (Concept Lattices as Information Channels), a framework that reads each concept lattice as an information channel between odorants and neurons and follows it along the whole $\varphi$-sweep, both for individual odorants and neurons and for the population. Second, we delimit the regions of each entropy triangle that the closure of FCA makes reachable, analytically for the SMET and with random contexts for both triangles, computed on the complete lattices. Third, we turn F\"oldi\'ak's properties into testable hypotheses. Margin-preserving randomizations that keep the specificity of each neuron, the sparseness of each odorant's representation, or both, reveal which of these properties shapes each informational trajectory, and single out the levels of activation at which the specific pairing of odorants and neurons, related to semantic explicitness, adds structure of its own. Fourth, we apply the framework to the \celegans{} sensorium at three concentrations, for excitatory and inhibitory responses. The resulting account shows that the informational organization of the sensorium is set mainly by the tuning of its few neurons, which yields a much smaller vocabulary of odorant groups than a random relation of the same size and density, and that the specific pairing of odorants and neurons adds structure at particular levels of activation.
\section{Methods}\label{sec:methods}

\subsection{Dataset and response representation}\label{sec:data}

We use the multineuronal calcium recordings ($\Delta F/F_0$) of immobilized young adults published by Lin et al.~\cite{lin2023, lin2023data}, restricted to the volatile odorants: $|G| = 23$ odorants (Additional file~1: Table~S2) presented at three dilutions, $10^{-4}$, $10^{-5}$ and $10^{-6}$, and $|M| = 11$ bilateral chemosensory neuron pairs: ADF, ADL, ASE, ASG, ASH, ASI, ASJ, ASK, AWA, AWB and AWC. Since the responses of left and right neurons are strongly correlated~\cite{bokman2024}, they were averaged into a single variable per neuron pair.

\begin{figure}[h]
\centering
\begin{subfigure}[h]{0.329\linewidth}\centering\includegraphics[width=\linewidth]{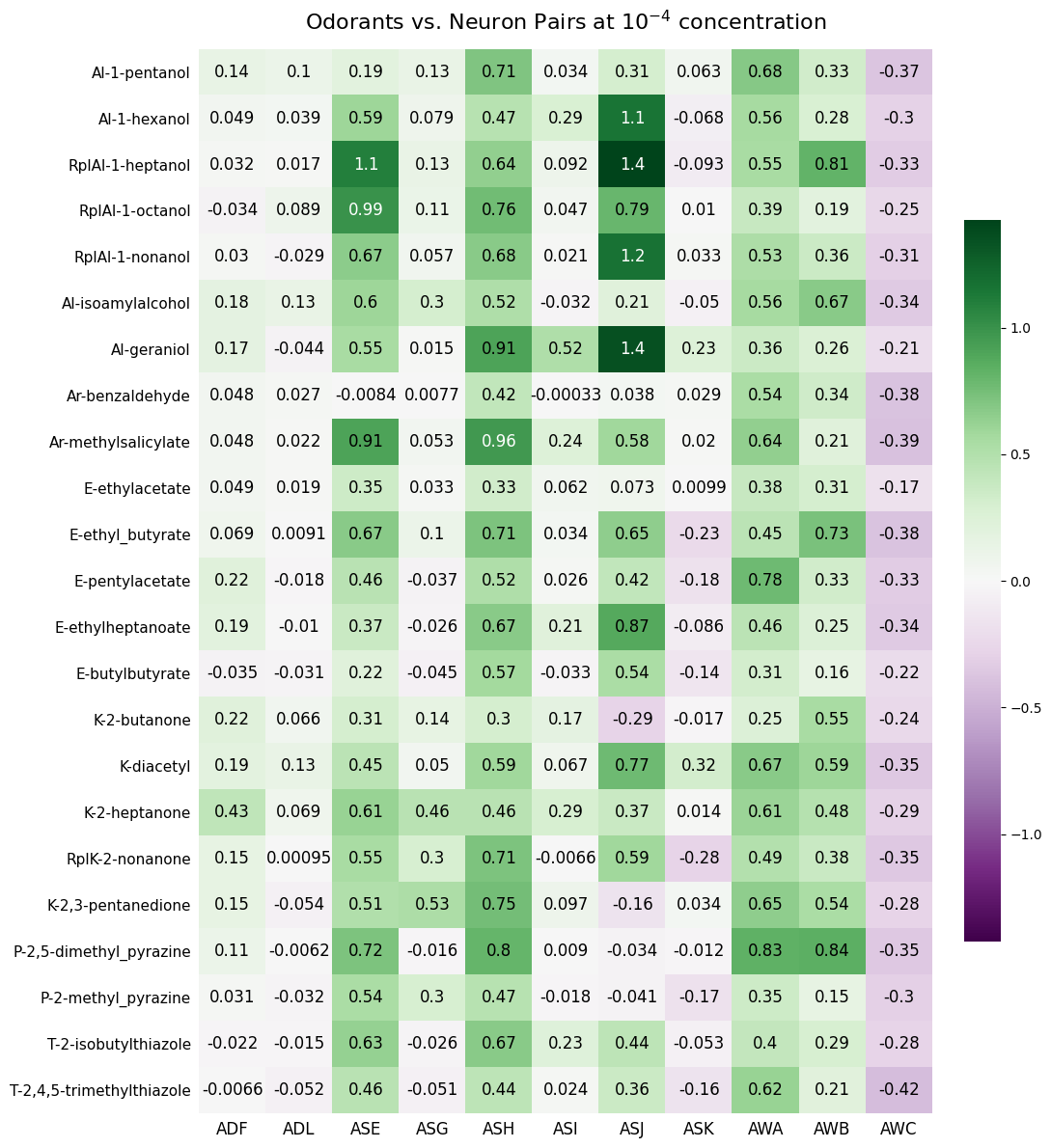}\caption{$10^{-4}$.}\end{subfigure}\hfill
\begin{subfigure}[h]{0.329\linewidth}\centering\includegraphics[width=\linewidth]{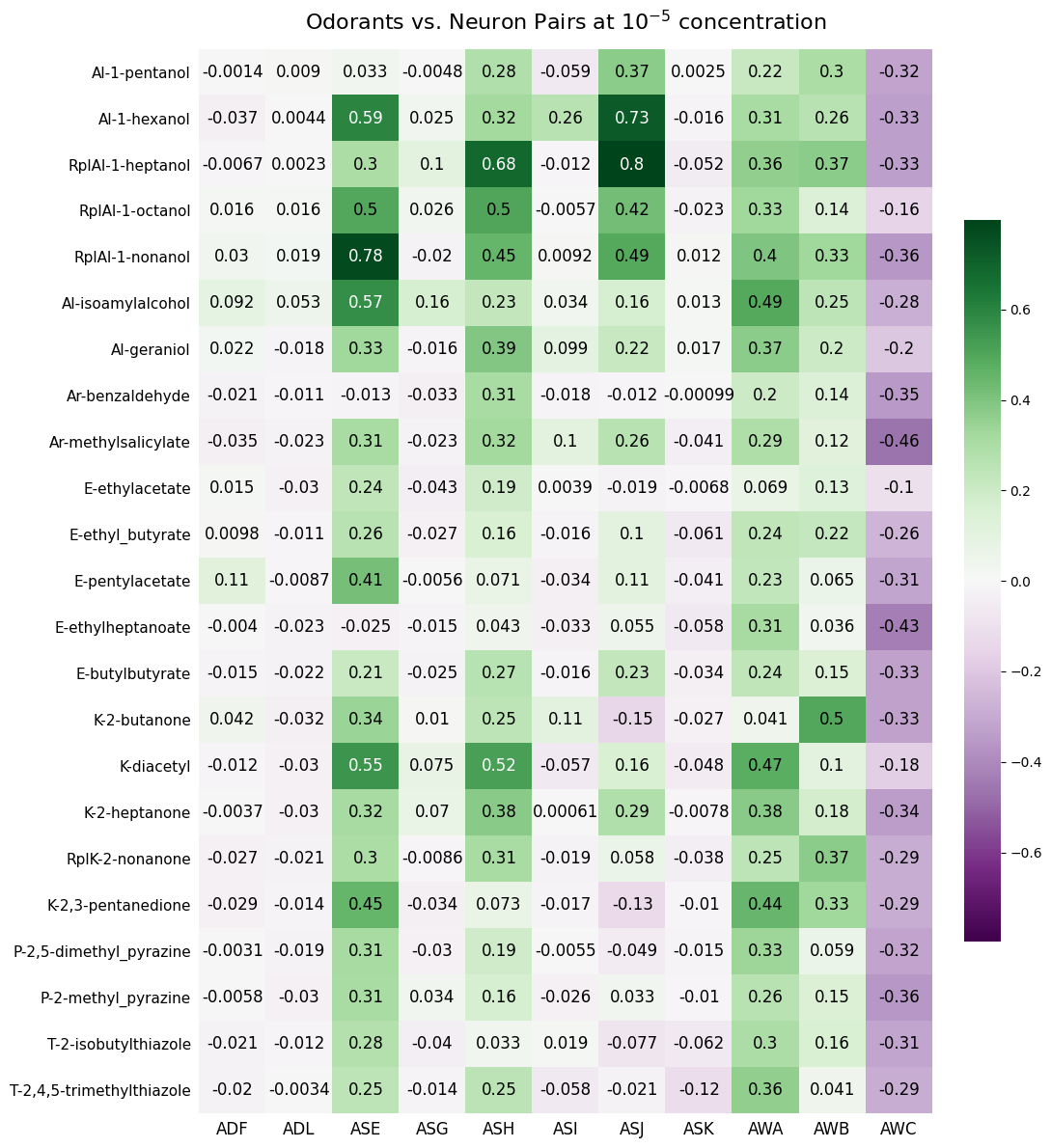}\caption{$10^{-5}$.}\end{subfigure}\hfill
\begin{subfigure}[h]{0.329\linewidth}\centering\includegraphics[width=\linewidth]{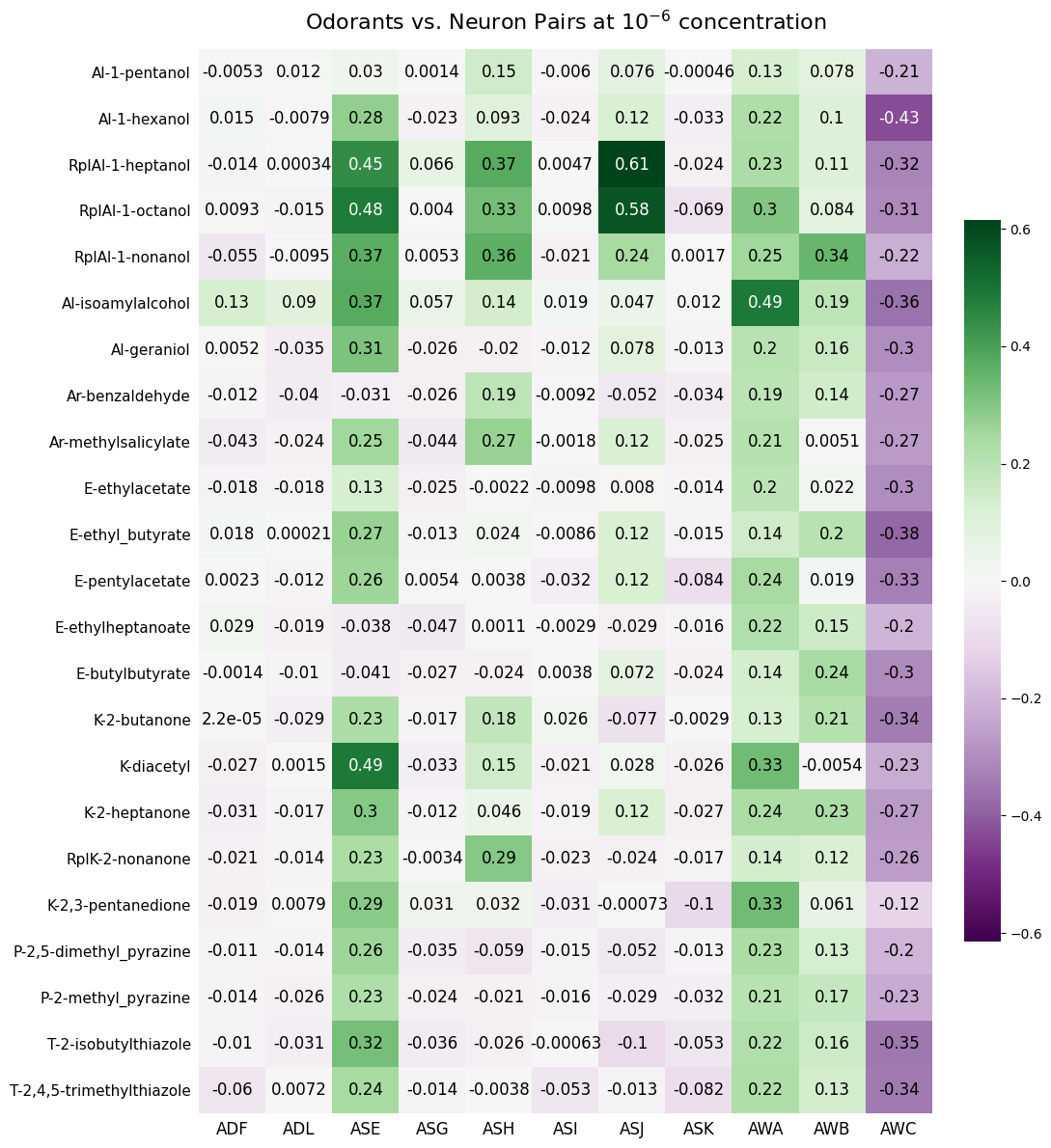}\caption{$10^{-6}$.}\end{subfigure}
\caption{Graded odorant--neuron response matrices $R^{(c)}$ at the three dilutions, obtained from the recordings of Lin et al.~\cite{lin2023}. Positive values (green) indicate activation and negative values (purple) inhibition. Each panel has its own colour scale, symmetric around zero, since response amplitudes decrease with dilution. Odorant names carry the prefixes of their chemical class (Additional file~1: Table~S2).}\label{fig:matrix}
\end{figure}

For each odorant--neuron pair, the time point with the largest absolute deflection from baseline was located and the mean response was computed in a symmetric 4-second window centred on it, preserving its sign\footnote{This differs slightly from the procedure of Lin et al.~\cite{lin2023}, who worked directly with the peaks.}, so that excitatory and inhibitory responses are kept as positive and negative values. For each dilution $c$, the responses of the mean trace of all presentations define a graded matrix $R^{(c)} \in \mathbb{R}^{23\times 11}$ whose rows are odorants and whose columns are neuron pairs (Fig.~\ref{fig:matrix}). This matrix is the one analysed with \KFCAabb{} in our previous work~\cite{reyner2026nn}.

The information-theoretic analysis of the population requires several complete odorant--neuron matrices drawn from the same recordings. In the experiments, however, each animal was presented with a single odorant at a single dilution~\cite{lin2023}, so for each pair $(g,m)$ and dilution $c$ the dataset contains a set of $N^{(c)}_{gm}$ single-presentation traces (from 18 to 150 at $10^{-4}$) that do not identify the animal of origin. We therefore assemble \emph{virtual worms}. Their number is the smallest number of traces available for any pair, $K_c = \min_{g,m} N^{(c)}_{gm}$, which gives $K_c = 18$ at $10^{-4}$ and $K_c = 12$ at $10^{-5}$ and $10^{-6}$. For each pair, $K_c$ distinct traces are drawn at random without replacement (fixed seed), and the $k$-th trace is assigned to the $k$-th virtual worm. Each virtual worm is thus a complete signed matrix $R^{(c)}_k$ with one single-presentation response per pair. It is not a biological individual, since different entries come from different presentations and, in general, from different animals: the set of virtual worms is a resampling of the recorded variability, not a sample of inter-individual differences. The \emph{averaged worm} is their entry-wise mean, $\bar R^{(c)}$. It is closely related to $R^{(c)}$ (Pearson correlation 0.97 at $10^{-4}$), and at the same threshold their binary contexts share on average 95\% of their incidences at $10^{-4}$, and 89\% and 86\% at $10^{-5}$ and $10^{-6}$, so the published lattices of $R^{(c)}$~\cite{reyner2026nn} remain a valid reference for interpreting the informational results. Individual neuron and odorant trajectories are computed on the averaged worm, whereas population trajectories pool, at each threshold, the averaged worm and the $K_c$ virtual worms.

\subsection{Formal Concept Analysis}\label{sec:fca}

FCA describes a binary relation $I \subseteq G\times M$ between a set of objects $G$ and a set of attributes $M$, gathered in a formal context $\mathbb{K} = (G, M, I)$~\cite{ganter1999}. Here, objects are odorants and attributes are neuron pairs. The relation induces a Galois connection between sets of odorants $A\subseteq G$ and sets of neurons $B\subseteq M$ through the derivation operators
\begin{equation}
A\up = \{m\in M \mid gIm \text{ for all } g\in A\},\qquad
B\down = \{g\in G \mid gIm \text{ for all } m\in B\},
\end{equation}
which return the neurons activated by every odorant in $A$ and the odorants that activate every neuron in $B$. A \emph{formal concept} is a pair $(A,B)$ such that $A\up = B$ and $B\down = A$; $A$ is its \emph{extent} and $B$ its \emph{intent}. The compositions $A\mapsto A^{\uparrow\downarrow}$ and $B\mapsto B^{\downarrow\uparrow}$ are closure operators, with two direct consequences for the sensorium. First, odorants with identical neuronal profiles at a given threshold belong to exactly the same concepts and are indistinguishable in that representation. Second, neuronal activations are not freely combinable: if every odorant that activates one neuron also activates another, the first activation implies the second. Concepts ordered by extent inclusion form a complete lattice $\mathfrak{B}(\mathbb{K})$, the \emph{concept lattice}, whose top concept contains all odorants and whose bottom concept contains all neurons. A guide to reading the lattice diagrams is given in Additional file~1: Section~S2. All the concepts of each context are enumerated with the Next Closure algorithm~\cite{ganter2010}.

\subsubsection{\KFCA}\label{sec:kfca}

\KFCAabb{} extends this construction to graded relations~\cite{valverde2016,valverde2018kfca}. Operationally, for each matrix $R$ it generates a family of binary contexts $\Kphi = (G, M, I_\varphi)$ indexed by the threshold of existence $\varphi$. For $\varphi\ge 0$ (the $\Rmin$ branch, activation), $I_\varphi(g,m) = 1$ iff $R(g,m)\ge \varphi$, and for $\varphi<0$ (the $\Rmax$ branch, inhibition), $I_\varphi(g,m) = 1$ iff $R(g,m)\le \varphi$. Increasing $|\varphi|$ imposes a stricter criterion for considering that an odorant activates (or inhibits) a neuron: permissive thresholds retain weak responses and dense contexts, whereas stringent thresholds retain only the strongest relations. Since $\varphi$ is an absolute response level, it has the same meaning at every concentration; only the explorable range changes. The thresholds of the sweep are those of the \KFCAabb{} analysis of the population matrices in our previous work~\cite{reyner2026nn}, so that the results can be compared point by point with those lattices: 131, 91 and 76 thresholds for activation and 27, 73 and 97 for inhibition at $10^{-4}$, $10^{-5}$ and $10^{-6}$, respectively.

\subsubsection{Randomized formal contexts}\label{sec:nulls}

The closure that turns subsets of odorants and neurons into concepts imposes a structure of its own, which can limit the values that any information measure computed on the concepts may take. To tell this structure apart from the one contributed by the data, random formal contexts are generated in two ways: \emph{Bernoulli contexts}, which only fix the size and density of the context, and \emph{margin-preserving contexts}, which also keep the row and column sums of an empirical context, so that the organization that follows from the specificity of the neurons and the sparseness of the odorants can be told apart from the one that depends on the specific pairing of odorants and neurons.

\paragraph{Bernoulli contexts and ensembles.}
In a Bernoulli context each incidence is present independently with probability $p$, its density, so the values that a quantity takes over many such contexts describe what FCA alone produces for contexts of that size and density. We use twenty densities geometrically spaced between 0.01 and 0.5 and between 0.5 and 0.99, on contexts of sizes $10\times10$, $20\times20$, $30\times30$, $40\times40$, $10\times40$ and $23\times11$, the size of the olfactory contexts, with 250 contexts per size and density (50 for $40\times40$). When several contexts are analysed together, their similarity matters as well: a \emph{Bernoulli ensemble} of $N$ contexts is obtained by drawing a template context and $N$ copies of it in which each entry is redrawn with probability $\varepsilon$: all copies keep density $p$, and the \emph{redraw probability} $\varepsilon$ sets how different they are, from identical ($\varepsilon = 0$) to independent ($\varepsilon = 1$). We use ensembles of $N=19$ contexts of size $23\times11$, as many as the worms at $10^{-4}$, for the twenty densities and $\varepsilon\in\{0, 0.1, 0.25, 0.5, 0.75, 1\}$ (100 ensembles each). Ensembles are also matched to the worms at every threshold and concentration: $p$ is set to their mean density $\hat p$, and $\varepsilon$ to the value $\hat\varepsilon$ for which two contexts of the ensemble differ, on average, in the same fraction of entries as two worms\footnote{Two contexts of an ensemble differ in a given entry with probability $[1-(1-\varepsilon)^2]\,2p(1-p)$. If $\hat p$ is the mean density of the worms and $\bar D$ the mean fraction of entries in which two of them differ, $\hat\varepsilon = 1-\sqrt{1-\bar D/(2\hat p(1-\hat p))}$.}. The values of a quantity over Bernoulli contexts or ensembles with given parameters form its \emph{random-context locus}. Falling outside it does not make a value invalid; it only means that the value departs from what FCA produces from a random relation.

\paragraph{Margin-preserving contexts.}
In a binary context, the number of neurons that respond to an odorant reflects the \emph{sparseness} of its code and the number of odorants that activate a neuron reflects its \emph{specificity}, the first two properties of F\"oldi\'ak~\cite{foldiak2009}; semantic explicitness is not determined by these cardinalities alone, but by which odorants activate which neurons. A randomization that keeps every row and column sum therefore preserves sparseness and specificity while destroying any further organization of the relation, so any departure of the data from it must come from the specific pairing of odorants and neurons, that is, from the level of the relation at which semantic explicitness resides. Whether such a pairing groups odorants by meaningful properties, such as their chemical class or valence, is then read in the corresponding concept lattices. Such contexts are sampled by swap randomization~\cite{gionis2007,ryser1957}, which exchanges pairs of incidences without changing any margin; we use the curveball algorithm~\cite{strona2014,carstens2015}, with $20|G|$ trades per sample starting from the empirical context. Two weaker variants keep only one margin: \emph{column-preserving} contexts permute the incidences within each column, keeping the specificity of every neuron while the sparseness of the odorants becomes random, and \emph{row-preserving} contexts permute them within each row, keeping the sparseness of every odorant while the specificity of the neurons becomes random. Pooled contexts are randomized independently. Each variant is repeated 200 times per threshold, and a quantity is said to depart from a variant when it falls outside the central 95\% of its values; the bands are descriptive, computed threshold by threshold without correction for multiple comparisons. Comparing the three variants therefore attributes each quantity to specificity, to sparseness, or to the specific pairing of odorants and neurons associated with semantic explicitness.

\subsection{Entropy triangles}\label{sec:triangles}

For a discrete random variable $X\sim P_X$ with Shannon entropy $H_{P_X}$~\cite{shannon1948}, the maximum entropy is that of the uniform distribution, $H_{U_X} = \log|\mathcal{X}|$, and $\Delta H_{P_X} = H_{U_X} - H_{P_X}$ is the part of this budget that the distribution does not realize. Entropy triangles decompose such budgets into three normalized components that add to one, and represent each distribution as a point of a ternary diagram~\cite{valverde2010,valverde2020tkde}.

\begin{figure}[h]
\centering
\includegraphics[width=0.6\linewidth]{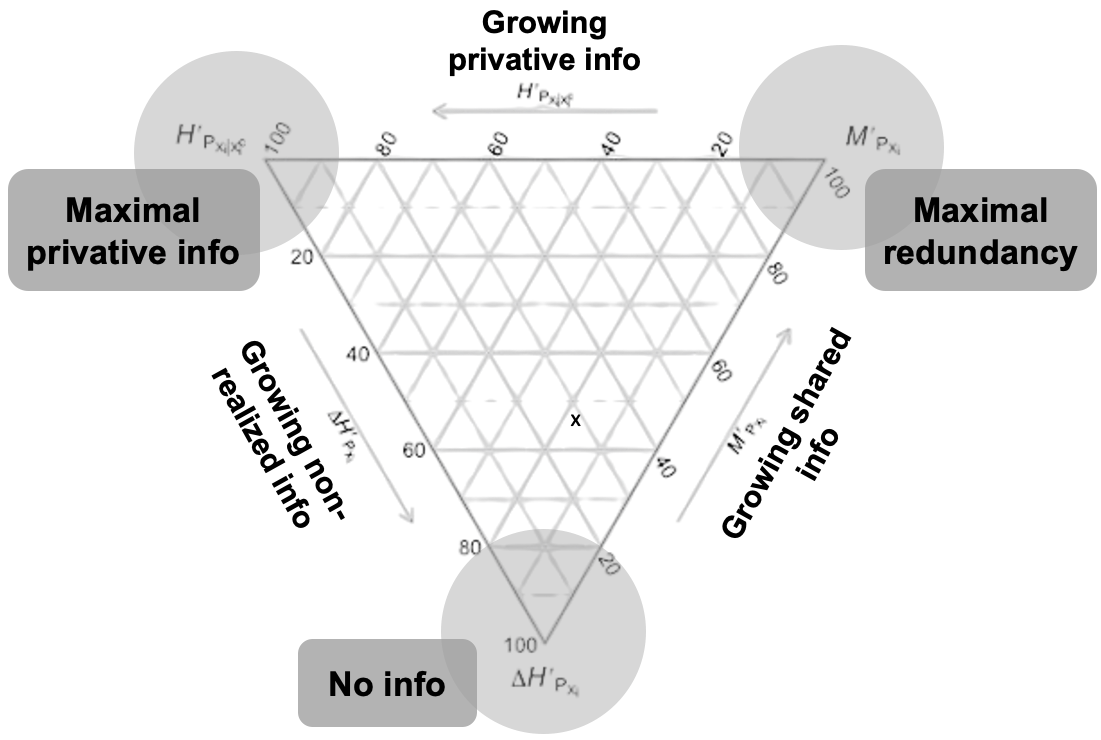}
\caption{SMET scheme.}\label{fig:smet-guide}
\end{figure}

\paragraph{Source Multivariate Entropy Triangle.}
The SMET describes how information is stored within a random vector $\mathbf{X} = (X_i)_{i\in\mathcal{I}}$~\cite{valverde2017}. For each component, its entropy budget splits into the unrealized part, the part shared with the other components $\mathbf{X}^c_i$ and the part that is \emph{privative} to it:
\begin{equation}\label{eq:smet}
\dHp_{P_{X_i}} + \Mp_{P_{X_i}} + \VIp_{P_{X_i}} = 1,\qquad
\dHp_{P_{X_i}} = \frac{\Delta H_{P_{X_i}}}{H_{U_{X_i}}},\quad
\VIp_{P_{X_i}} = \frac{H_{P_{X_i|\mathbf{X}^c_i}}}{H_{U_{X_i}}},
\end{equation}
where $\Mp_{P_{X_i}}$ is the normalized information that $X_i$ shares with the other components. A variable close to the deterministic vertex is nearly constant, one close to the $\Mp$ vertex is largely predictable from the others, and one close to the $\VIp$ vertex carries information that the others do not (Fig.~\ref{fig:smet-guide}). The point of the whole vector adds the three quantities over the components and normalizes them by the sum of their maximum entropies. Following the convention of entropy triangles, the SMET is drawn pointing downwards.

\begin{figure}[h]
\centering
\includegraphics[width=0.55\linewidth]{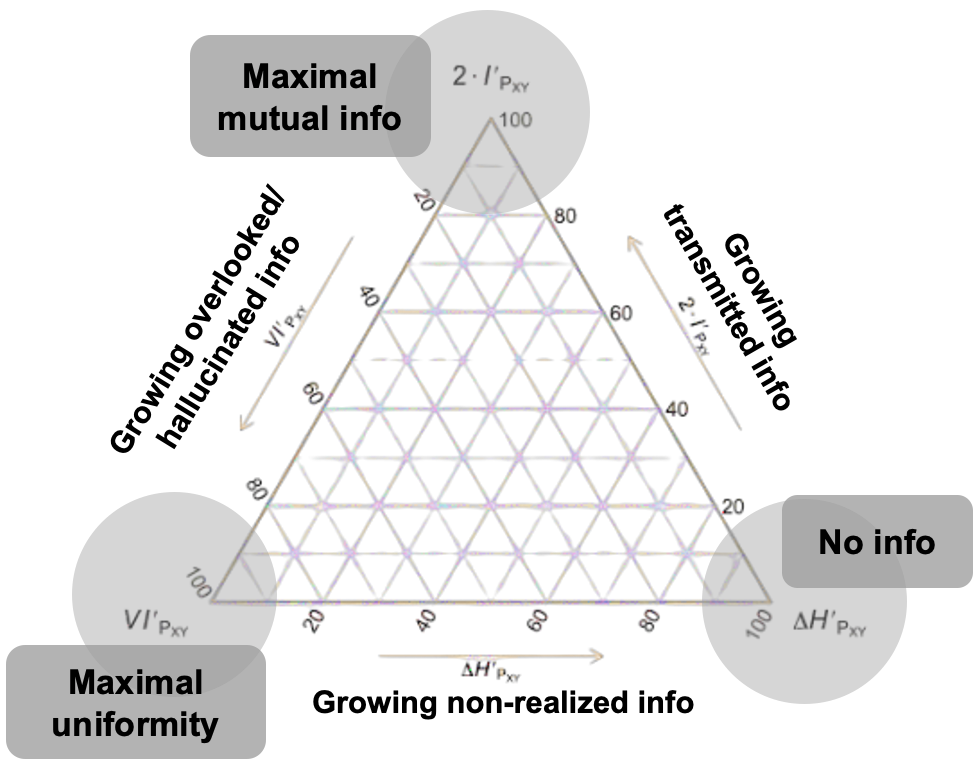}
\caption{CMET scheme.}\label{fig:cmet-guide}
\end{figure}

\paragraph{Channel Multivariate Entropy Triangle.}
The CMET describes the transmission of information between a multivariate source $\mathbf{X}$ and a multivariate destination $\mathbf{Y}$~\cite{valverde2018cmet}. We use its split form, in which each side is normalized by its own maximum entropy:
\begin{equation}\label{eq:cmet}
\dHp_{\mathbf{X}} + \Ip_{\mathbf{X}} + H'_{\mathbf{X}|\mathbf{Y}} = 1,\qquad
\dHp_{\mathbf{Y}} + \Ip_{\mathbf{Y}} + H'_{\mathbf{Y}|\mathbf{X}} = 1,
\end{equation}
where each term is the corresponding entropy divided by $H_{U_\mathbf{X}}$ or $H_{U_\mathbf{Y}}$. On the source side, $\Ip_\mathbf{X}$ is the fraction of the odorant information transmitted to the neurons, $H'_{\mathbf{X}|\mathbf{Y}}$ the fraction \emph{overlooked} by them and $\dHp_\mathbf{X}$ the fraction that the source does not realize and therefore cannot send. On the destination side, $\Ip_\mathbf{Y}$ is the fraction of the neuronal information received from the odorants, $H'_{\mathbf{Y}|\mathbf{X}}$ the fraction not supported by them, which we call \emph{hallucinated}, and $\dHp_\mathbf{Y}$ the unrealized fraction (Fig.~\ref{fig:cmet-guide}). CMETs are drawn pointing upwards, and further reading rules for both triangles are collected in Additional file~1: Section~S1.

Because all quantities are normalized by the maximum representable information rather than by response amplitudes, similar positions indicate similar balances of information even for contexts of different density or concentration; and since source and destination have different numbers of variables, the two splits of the CMET are not interchangeable.
%% Results
%% Part of main.tex, included with \input.

\section{Results}\label{sec:results}

%% Results: CLasIC
%% Part of main.tex, included with \input.

\subsection{CLasIC: Concept Lattices as Information Channels}\label{sec:clasic}

CLasIC combines \KFCAabb and entropy triangles. Its central idea is that a formal concept $(A,B)$ already expresses a mutual determination between two descriptions of the same system: the extent $A$ is the set of odorants sharing the neurons in $B$, and the intent $B$ is the set of neurons shared by the odorants in $A$. Each concept therefore links an odorant-side description with a neuron-side description, and the lattice as a whole can be read as a channel-like structure~\cite{reyner2025ijcnn}. We choose the forward reading according to the biological problem: odorants are the source $\mathbf{X}$ and neuronal responses the destination $\mathbf{Y}$. The pipeline proceeds as follows.
\begin{enumerate}
\item Each graded matrix $R$ is binarized at every threshold $\varphi$ of the sweep, giving the contexts $\Kphi$ (Section~\ref{sec:kfca}).
\item All formal concepts of $\Kphi$ are enumerated, $\Bphi = \{(X_k, Y_k)\}_{k=1}^{N_\varphi}$, where $X_k\subseteq G$ is an extent, $Y_k\subseteq M$ an intent and $N_\varphi$ the number of concepts.
\item The lattice is transformed into two binary membership matrices with one row per concept: the extent matrix $E_\varphi\in 2^{N_\varphi\times|G|}$, with $E_\varphi(k,g) = 1$ iff $g\in X_k$, and the intent matrix $J_\varphi\in 2^{N_\varphi\times|M|}$, with $J_\varphi(k,m)=1$ iff $m\in Y_k$. The same row of both matrices tells which group of odorants is associated with which group of neurons.
\item A probability model is estimated by treating the $N_\varphi$ concepts as equally likely observations. Each row of $E_\varphi$ is a realization of the source vector $\mathbf{X}_\varphi = (X_g)_{g\in G}$, where $X_g$ indicates whether odorant $g$ belongs to the extent, and each row of $J_\varphi$ a realization of the destination vector $\mathbf{Y}_\varphi = (Y_m)_{m\in M}$. The joint model is the empirical distribution of the paired rows, and its marginals give the models of each side and of each single odorant or neuron; for instance, $P_{X_g}(1)$ is the fraction of concepts whose extent contains $g$. When several contexts are analysed together, their matrices are stacked and all their concepts are treated as observations of the same model.
\item The four entropy triangles are computed. Each SMET gives one point per odorant or neuron and threshold, whose average is the population point per threshold, and each split of the CMET one point per threshold.
\end{enumerate}
Repeating the procedure along the sweep yields trajectories in entropy space. Since the analysis is performed on the closure-derived matrices, it describes the relational organization of the sensorium instead of the raw activity. Every point of a trajectory corresponds to a specific lattice, so CLasIC links two levels of description: the triangles locate where redundancy increases, where privative information is preserved or where transmission changes (quantitative), and the lattices explain which odorants and neurons are responsible (qualitative).

An important consequence of the construction concerns the channel. In a single context, the extent of a concept determines its intent and vice versa, so $H_{P_\mathbf{X}} = H_{P_\mathbf{Y}} = I_{P_{\mathbf{X}\mathbf{Y}}} = \log N_\varphi$: the CMET of one context is confined to the edge where both conditional entropies vanish, and its position along that edge depends only on the number of concepts. The conditional entropies become informative only when several contexts are pooled, since the same extent may then appear in several virtual worms with different intents. For this reason the population analysis pools the averaged and virtual worms, so that the overlooked and hallucinated information measure how reproducible the odorant--neuron relation is across presentations.

%% Results: structural limits
%% Part of main.tex, included with \input.

\subsection{Structural limits of information transmission in concept lattices}\label{sec:limits}

Before attributing biological meaning to the triangles, we need to know which of their regions can be reached at all. We therefore applied CLasIC to Bernoulli contexts, one at a time and pooled in ensembles in the same way as the worms are pooled.

\paragraph{The SMET of one context.}
The geometry of the SMET of a single context follows from a simple property: all the intents are different, since each belongs to exactly one concept. To know whether an intent contains a given attribute $m$, it is therefore usually enough to look at its other attributes, which already identify the intent. The only exception is a pair of intents that differ only in $m$, which we call \emph{1-neighbours} with respect to $m$. Since this first instantiation of CLasIC treats the $N_\varphi$ concepts as equally likely (Section~\ref{sec:clasic}), each such pair has probability $2/N_\varphi$ and contributes one bit of uncertainty about $m$ given the other attributes, whereas every other intent contributes none. With $t_m$ pairs of 1-neighbours among $N_\varphi$ concepts, and $q_m$ the fraction of intents that contain $m$,
\begin{equation}\label{eq:vi-bound}
\VIp_{P_{Y_m}} = \frac{2t_m}{N_\varphi} \le 2\min(q_m, 1-q_m),
\end{equation}
where the bound holds because every pair of 1-neighbours contains one intent with $m$ and one without it. The same argument applies to the extents. Both the equality and the bound are thus a consequence of the equiprobability of the concepts: if the concepts had different probabilities, the uncertainty contributed by a pair of 1-neighbours would depend on the probabilities of its two intents, and the privative information could exceed $2\min(q_m,1-q_m)$. Under equiprobability, and unless $q_m = 1/2$, this bound is smaller than the total information of the attribute, so the rest must be shared with the other attributes: only an attribute present in half of the concepts can be entirely privative, and the region next to the edge $\Mp = 0$ is out of reach.

\begin{figure}[h]
    \centering
    \begin{subfigure}[t]{0.24\linewidth}\centering\includegraphics[width=\linewidth]{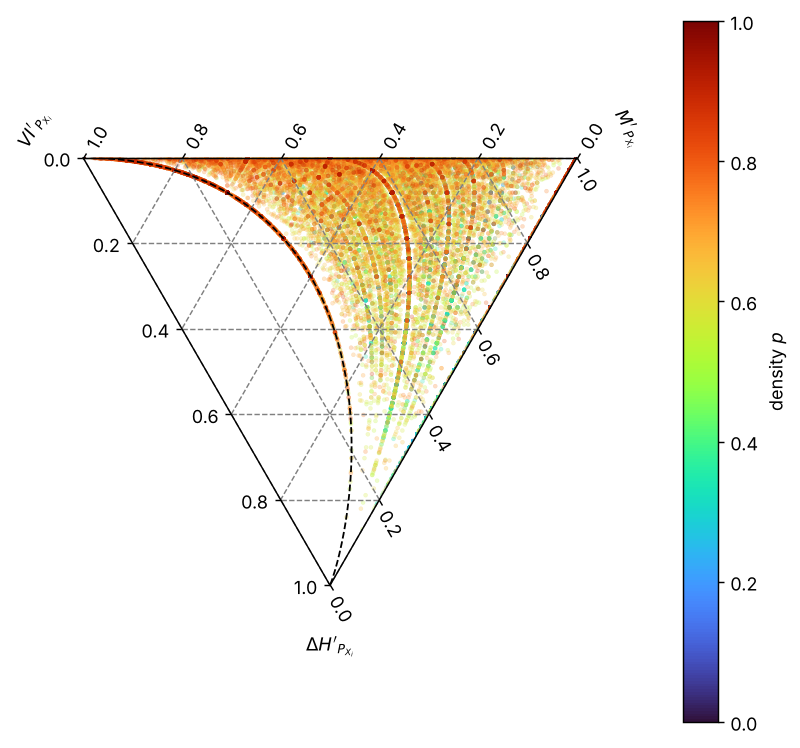}\caption{$10\times10$.}
    \end{subfigure}
    \hfill
    \begin{subfigure}[t]{0.24\linewidth}\centering\includegraphics[width=\linewidth]{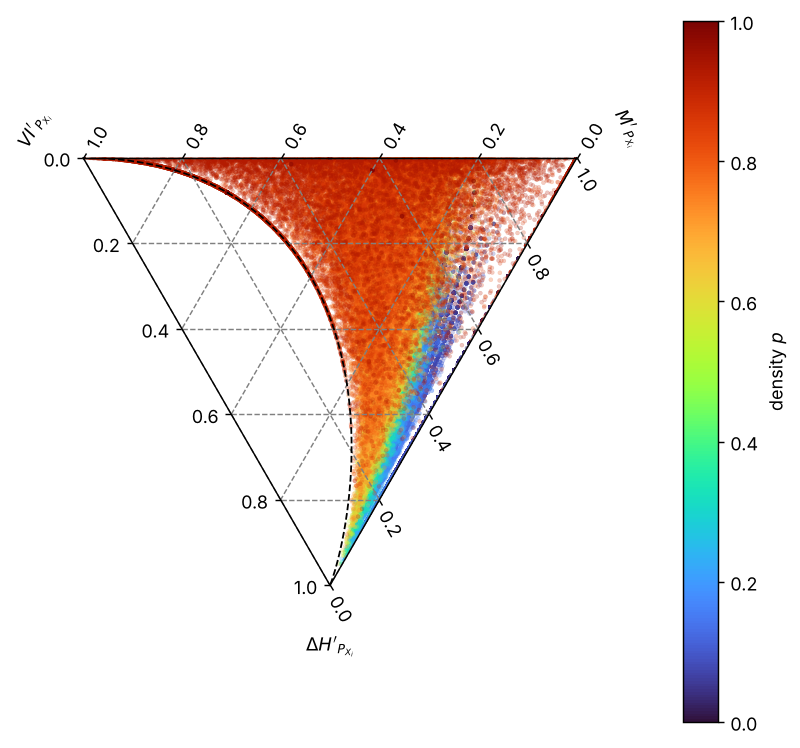}\caption{$30\times30$.}
    \end{subfigure}
    \hfill
    \begin{subfigure}[t]{0.24\linewidth}\centering\includegraphics[width=\linewidth]{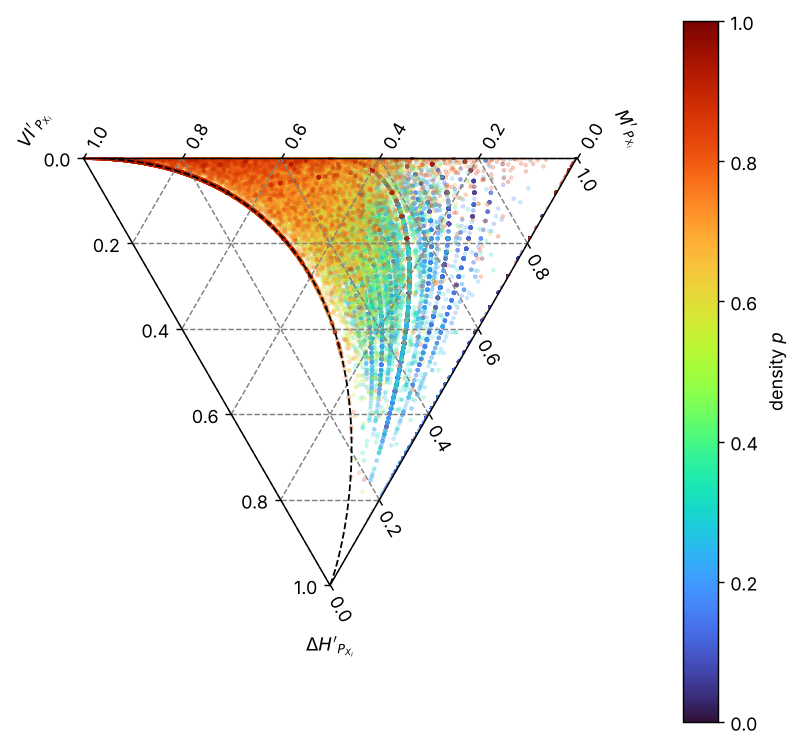}\caption{$23\times11$, neurons.}
    \end{subfigure}
    \hfill
    \begin{subfigure}[t]{0.24\linewidth}\centering\includegraphics[width=\linewidth]{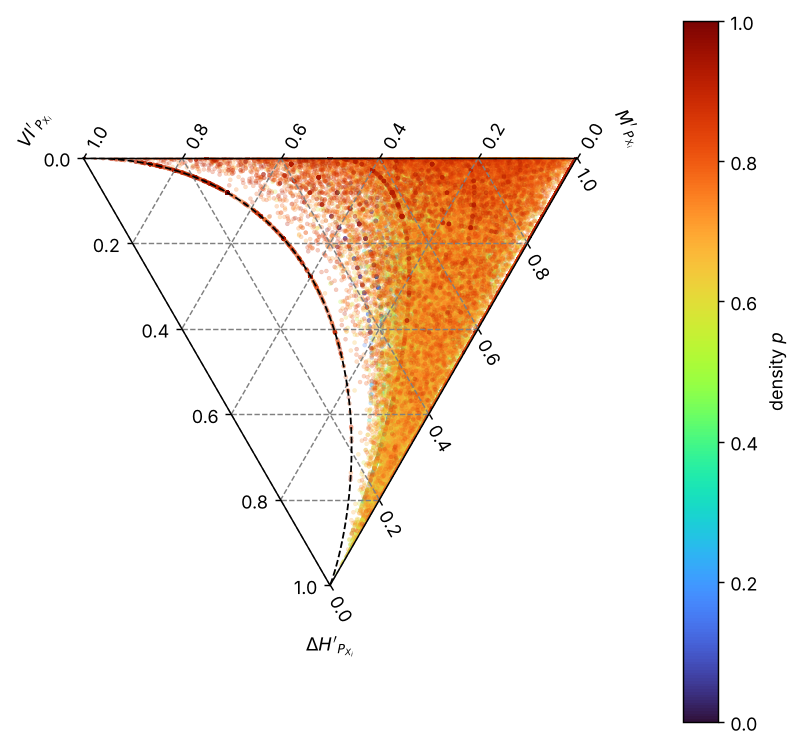}\caption{$23\times11$, odorants.}
    \end{subfigure}
    
    \caption{SMET of single Bernoulli contexts, one point per variable, coloured by density $p$. (a,b) Intents of square contexts; dashed line: $\VIp = 2\min(q,1-q)$. (c,d) Intents (neurons) and extents (odorants) of $23\times11$ contexts, the size of the olfactory contexts.}\label{fig:bernoulli-smet}
\end{figure}

This limit is the dashed line in Fig.~\ref{fig:bernoulli-smet}. No point crosses it, and density decides how close the attributes get to it: dense contexts have many concepts that differ in only a few attributes, so almost every concept has a 1-neighbour, whereas sparse contexts have few concepts and almost no 1-neighbours, so their attributes stay near the edge $\VIp = 0$. The shape of the context matters as much as its size. A concept is identified by both its extent and its intent, so the number of concepts is typically limited by the smaller side of the context, whose variables can be much more independent of each other than those of the larger side (Additional file~1: Section~S3). This asymmetry is directly relevant to the olfactory contexts, which have 23 odorants and 11 neurons (Fig.~\ref{fig:bernoulli-smet}c,d): the neuron SMET can reach most of the region allowed by the bound, whereas the odorant SMET is confined to low privative information. Low privative information of the odorants is thus expected from the shape of the context alone. How the odorants share neurons can therefore only be assessed by comparison with contexts of the same shape.

\begin{figure}[h]
\centering
\includegraphics[width=\linewidth]{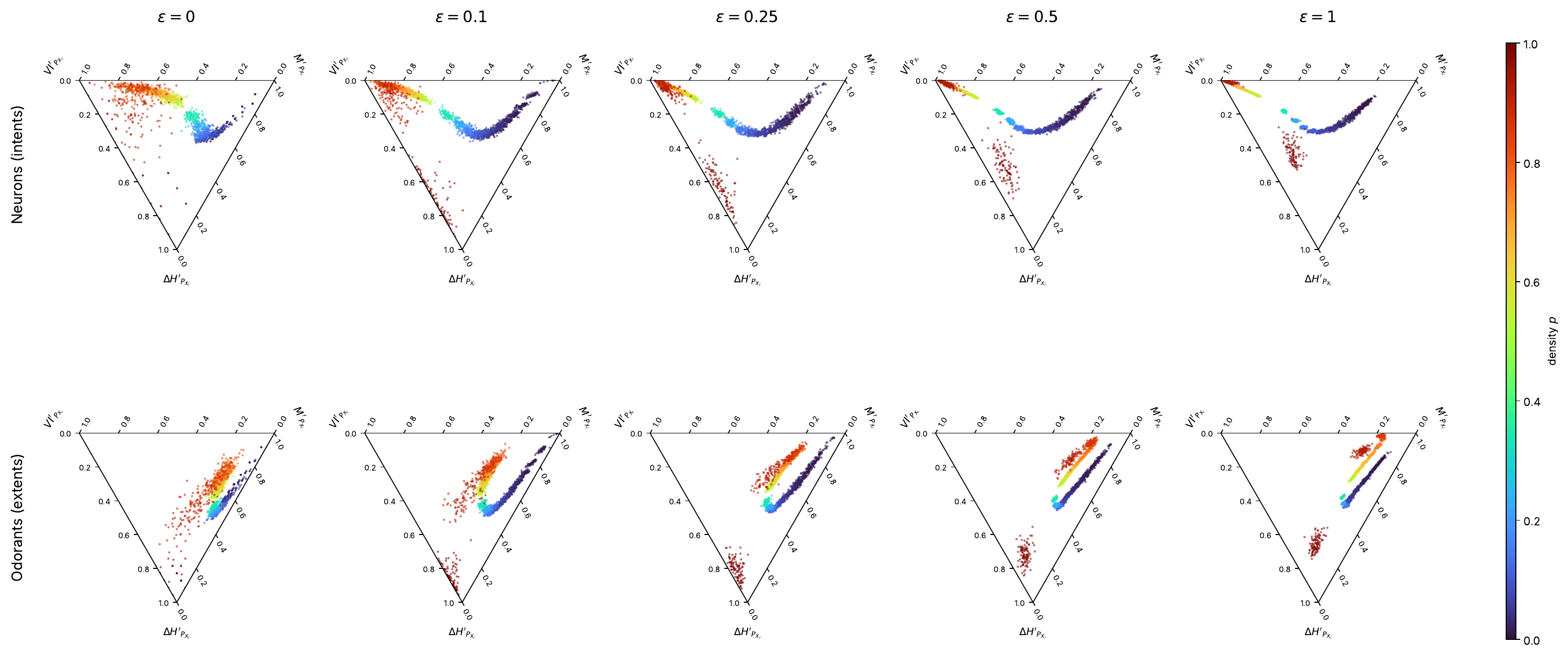}
\caption{Population SMET of $23\times11$ Bernoulli ensembles of 19 contexts for several redraw probabilities $\varepsilon$ (columns). Top: neurons (intents); bottom: odorants (extents). Points are coloured by density $p$.}\label{fig:bernoulli-ensembles}
\end{figure}

\paragraph{The SMET of several contexts.}
At the population level, each SMET point is the average over all odorants or all neurons of the pooled concepts. For Bernoulli ensembles of 19 contexts, these points draw a path as density increases (Fig.~\ref{fig:bernoulli-ensembles}). Sparse ensembles lie near the $\Mp$ vertex, since their few concepts describe variables that determine each other; as density grows the path turns towards the deterministic vertex and then, for neurons, towards the $\VIp$ vertex, while odorants return towards the $\Mp$ vertex. The more different the contexts of an ensemble, the closer the neurons get to the $\VIp$ vertex, because the pool mixes concepts that never appear together in a single context, which plays the same role as 1-neighbours. The position of an ensemble thus depends almost only on its density and on how different its contexts are, which is why the population trajectories are compared with ensembles matched to the worms in both parameters.

\begin{figure}[h]
\centering
\begin{subfigure}[t]{0.4\linewidth}
    \centering
    \includegraphics[width=\linewidth]{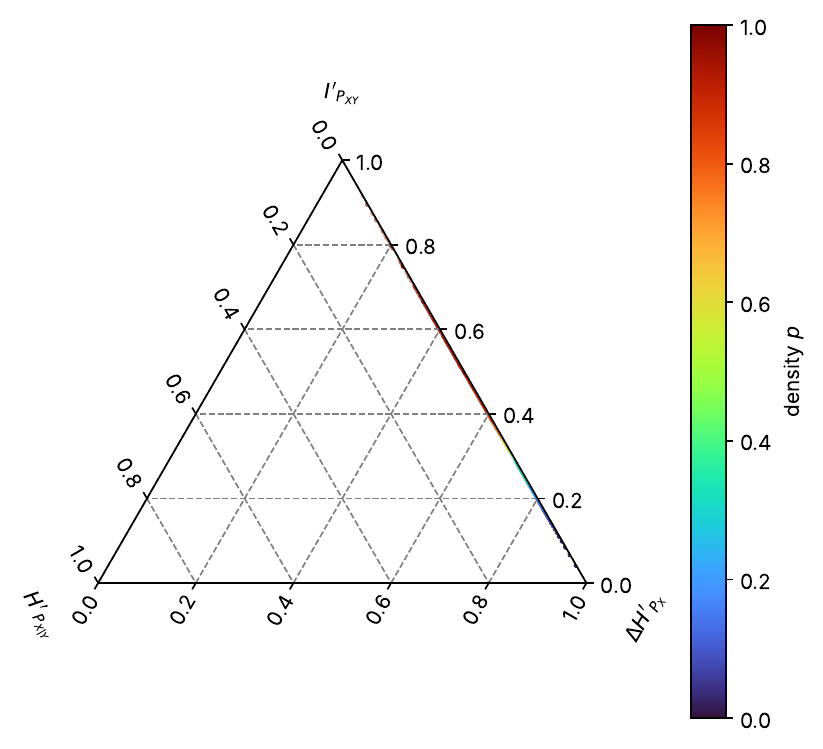}
    \caption{Single, odorant side.}
\end{subfigure}\hfill
\begin{subfigure}[t]{0.4\linewidth}
    \centering
    \includegraphics[width=\linewidth]{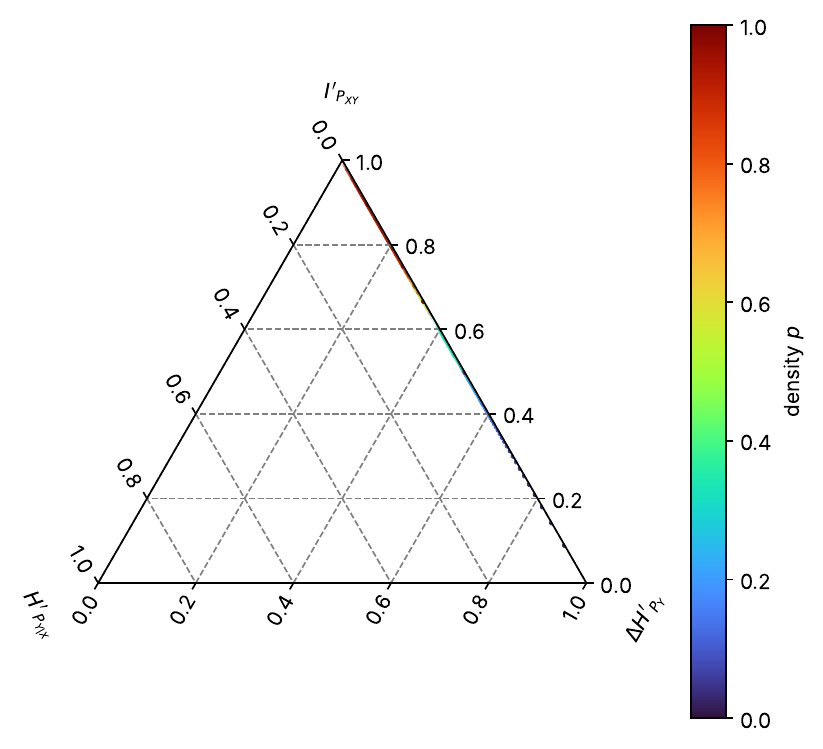}
    \caption{Single, neuron side.}
\end{subfigure}

\vspace{6pt}

\begin{subfigure}[t]{0.95\linewidth}
    \centering
    \includegraphics[width=\linewidth]{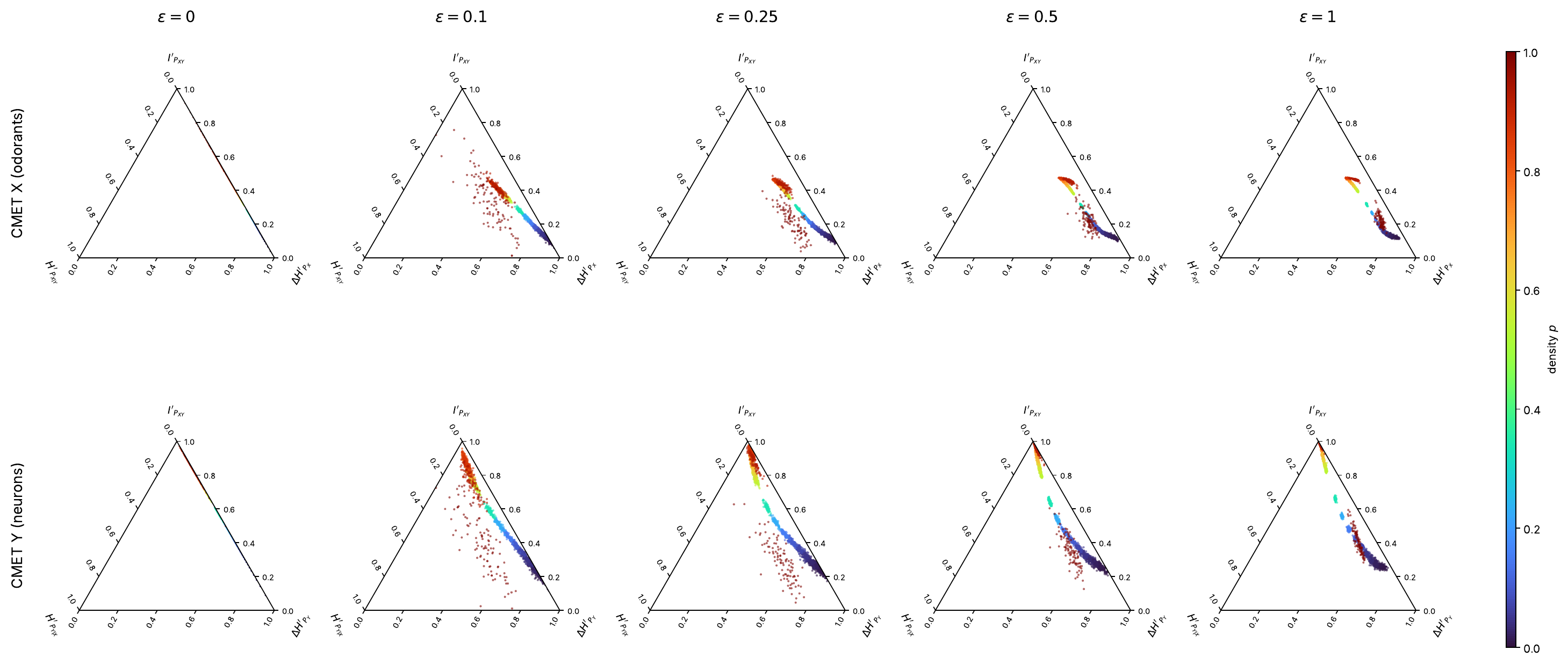}
    \caption{Ensembles, several $\varepsilon$.}
\end{subfigure}
\caption{CMET of $23\times11$ Bernoulli contexts. (a,b) Single contexts lie on the right edge, where both conditional entropies vanish. (c) Ensembles of 19 contexts leave the edge only slightly, mostly for small $\varepsilon$ and near-complete densities.}\label{fig:bernoulli-cmet}
\end{figure}

\paragraph{The CMET.}
In a single context, every CMET point lies on the right edge, where both conditional entropies vanish (Section~\ref{sec:clasic}), and climbs towards the $\Ip$ vertex as the number of concepts grows relative to the number of variables of that side. In rectangular contexts both sides transmit the same information, but the side with more variables compares it with a larger budget, so for the olfactory contexts the odorant-side CMET is the limited one, whereas the neuron-side CMET can climb much higher (Fig.~\ref{fig:bernoulli-cmet}a,b; other sizes and shapes are shown in Additional file~1: Fig.~S5). When the concepts of several contexts are pooled, the points leave the edge (Fig.~\ref{fig:bernoulli-cmet}c). This requires two things at once: the same extent has to appear in several contexts, for which they must be similar, and it has to come with different intents, for which they must differ. The largest departures therefore occur for small $\varepsilon$ and near-complete contexts, in which a single redrawn incidence changes many concepts; for most densities the conditional entropies remain small.

These results provide the references for the rest of the paper. The random-context locus of single $23\times11$ contexts is the reference for the individual trajectories of neurons and odorants, computed on the averaged worm, and the locus of ensembles matched in density and redraw probability to the worms is the reference for the population trajectories. In both cases, the margin-preserving contexts are used in addition, to separate what is due to the specificity of the neurons and the sparsity of the odorants from what is specific to the organization of the sensorium.

%% Results: neurons
%% Part of main.tex, included with \input.

\subsection{Neuron-specific information trajectories}\label{sec:neurons}

For every neuron and every $\varphi$, the intents of the averaged worm at $10^{-4}$ give one point in the SMET, and the sequence of points forms the trajectory of that neuron. We call \emph{upper edge} the one that joins the $\VIp$ and $\Mp$ vertices ($\dHp = 0$) and \emph{right edge} the one that joins the $\Mp$ and deterministic vertices ($\VIp = 0$). Three positions have a direct reading. A neuron that responds to every odorant appears in every intent and lies on the \emph{deterministic vertex}, since it distinguishes no concept from another. A neuron that responds to no odorant appears only in the bottom concept and moves along the \emph{right edge}, so every non-responding neuron follows the same path. A neuron present in about half of the concepts lies close to the \emph{upper edge}, nearer the $\VIp$ vertex when its presence cannot be predicted from the other neurons and nearer the $\Mp$ vertex when it can.

\begin{figure}[h]
\centering
\begin{subfigure}[t]{0.45\linewidth}
    \centering
    \includegraphics[width=\linewidth]{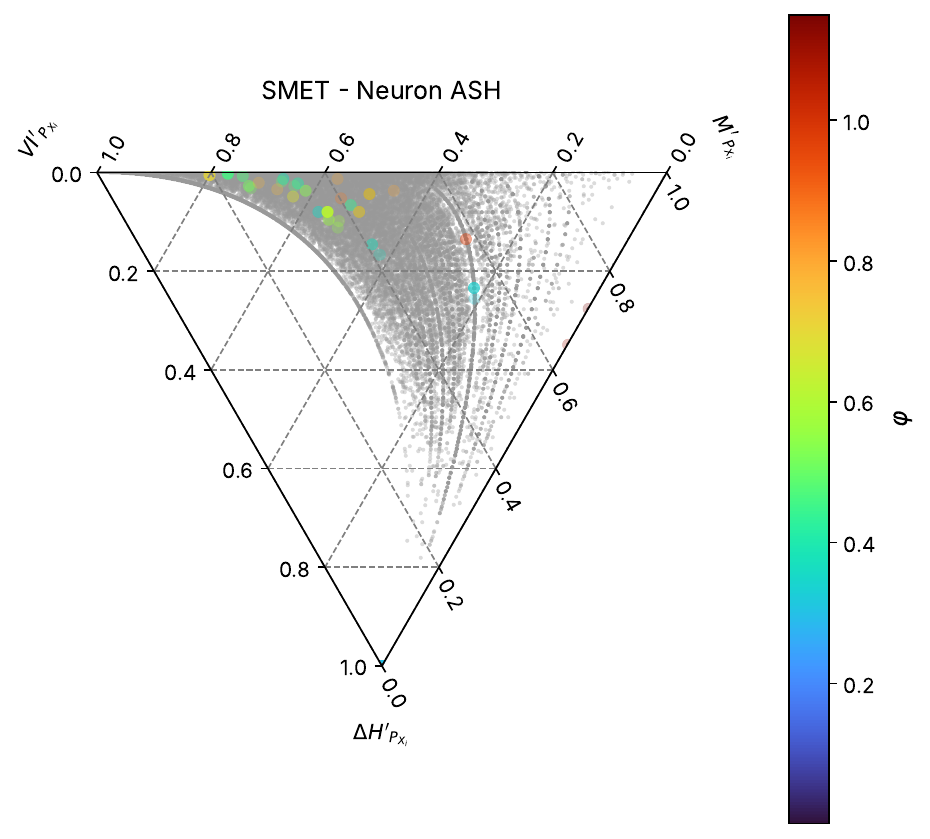}
    \caption{ASH.}
\end{subfigure}\hfill
\begin{subfigure}[t]{0.45\linewidth}
    \centering
    \includegraphics[width=\linewidth]{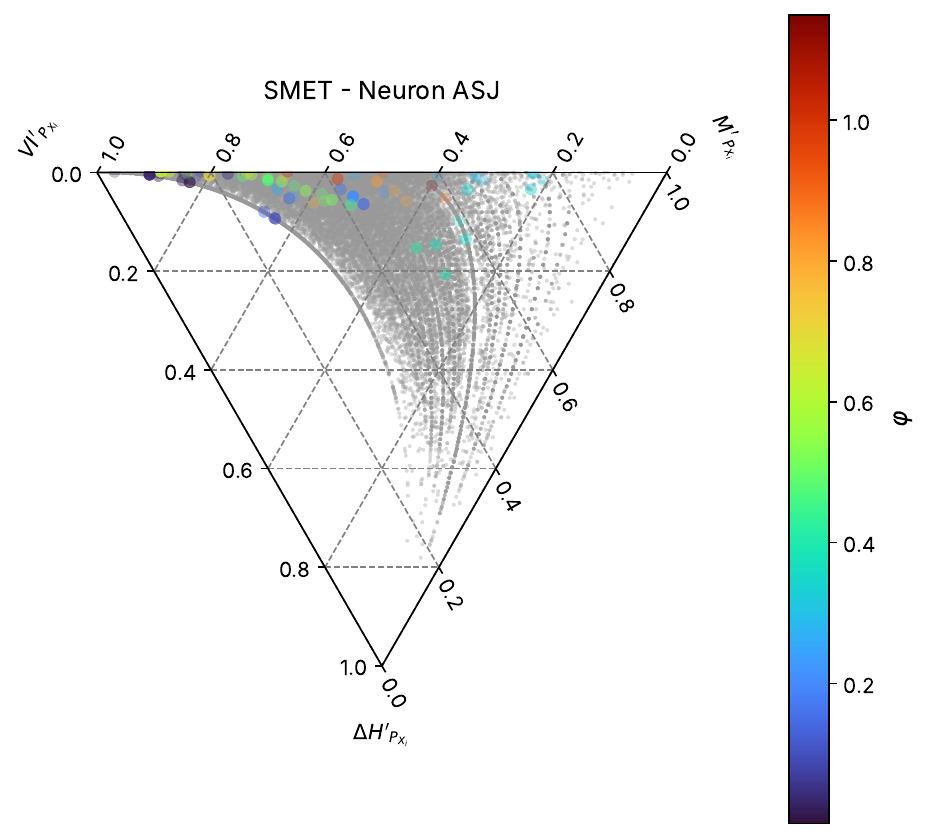}
    \caption{ASJ.}
\end{subfigure}

\vspace{6pt}

\begin{subfigure}[t]{0.45\linewidth}
    \centering
    \includegraphics[width=\linewidth]{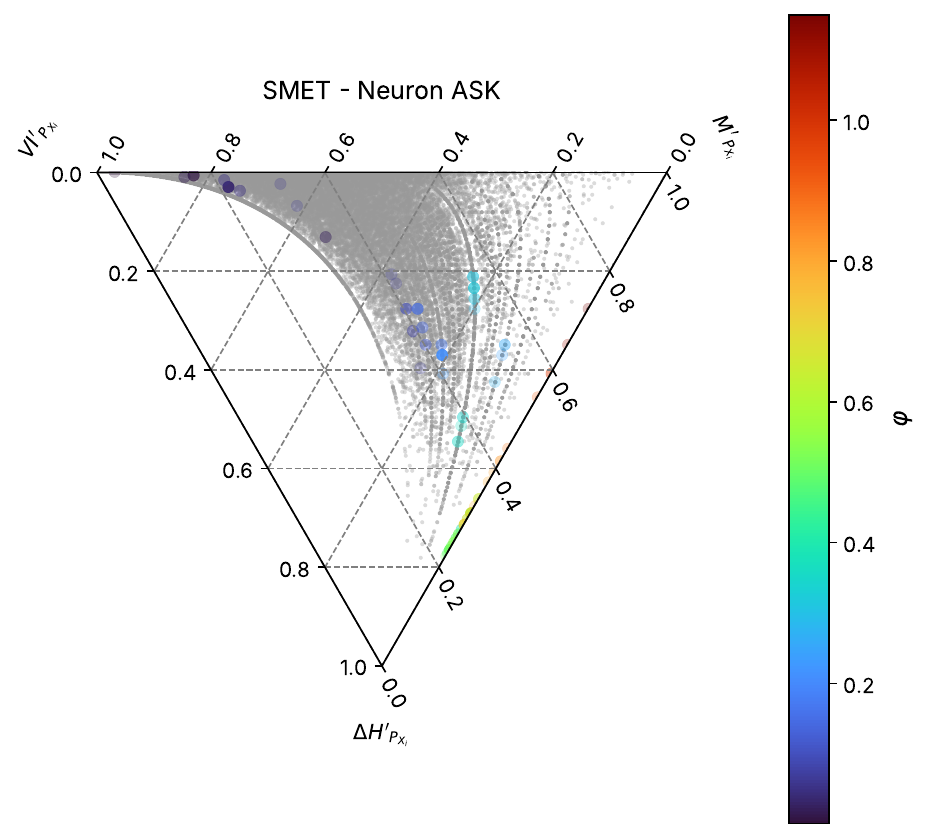}
    \caption{ASK.}
\end{subfigure}\hfill
\begin{subfigure}[t]{0.45\linewidth}
    \centering
    \includegraphics[width=\linewidth]{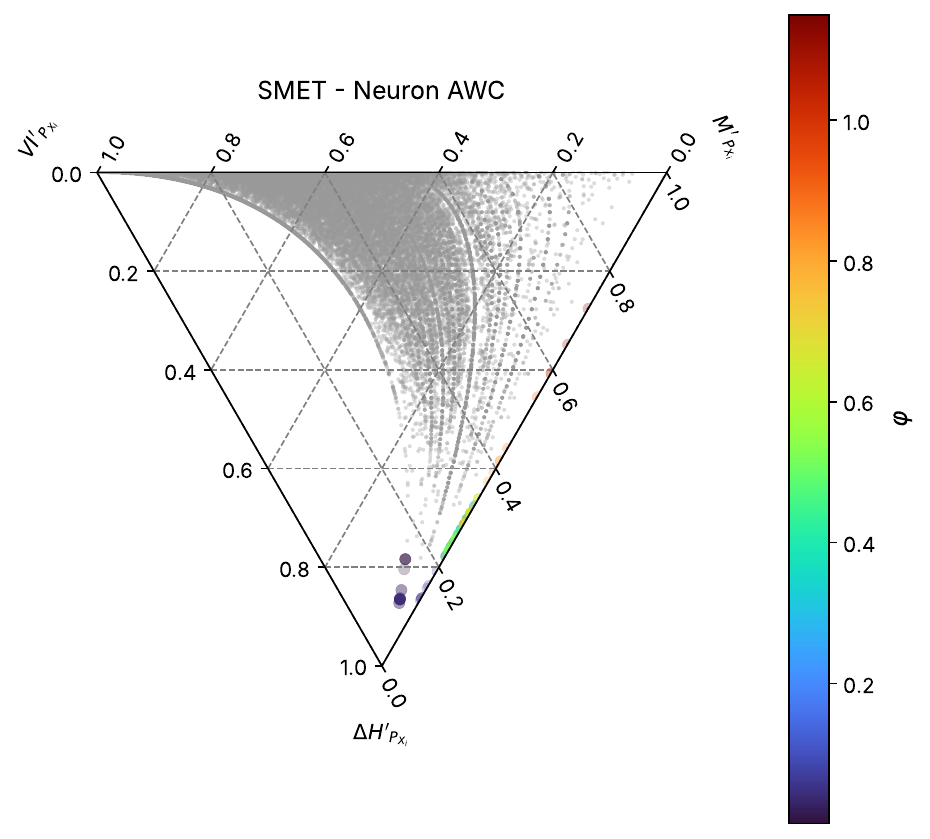}
    \caption{AWC.}
\end{subfigure}
\caption{Neuron-specific SMET trajectories of the averaged worm at $10^{-4}$ for excitatory responses, $\varphi\ge0$. Colour encodes $\varphi$. Grey: random-context locus of single $23\times11$ Bernoulli contexts.}\label{fig:neurons-pos}
\end{figure}

\paragraph{Excitatory responses.}
For $\varphi\ge 0$, the trajectories sort the eleven neurons into four types of behaviour, which coincide with what is known about their tuning (Fig.~\ref{fig:neurons-pos}a--d; the remaining neurons are shown in Additional file~1: Figs.~S6 and~S7):
\begin{itemize}
\item \emph{Broadly tuned neurons}: ASH, AWA, AWB and ASE respond to almost every odorant, start at the deterministic vertex and then run close to the upper edge.
\item \emph{A broadly tuned neuron dominated by a few strong responses}: ASJ never reaches the deterministic vertex, and its privative share first decreases and then grows again.
\item \emph{Narrowly tuned neurons}: ASK, ADF, ADL, ASG and ASI respond weakly to few odorants, start near the $\VIp$ vertex and descend to the right edge once they stop responding.
\item \emph{A non-responding neuron}: AWC has no positive response and stays on the right edge.
\end{itemize}

ASH is the clearest example of a broadly tuned neuron (Fig.~\ref{fig:neurons-pos}a). Up to $\varphi\approx 0.31$ it responds to every odorant, labels the top concept of the lattices~\cite{reyner2026nn} and lies on the deterministic vertex. Beyond this threshold it keeps responding to many odorants while the other neurons drop out, so its presence cannot be predicted from theirs and it keeps a large privative share over most of the sweep. AWA, AWB and ASE follow the same trajectory, ASE being the first to lose odorants and ASH the last. These four neurons have different behavioural roles, from olfaction (AWA, AWB) to nociception (ASH) and gustation (ASE)~\cite{ferkey2021}, but all are broadly tuned at high concentrations~\cite{lin2023}: the SMET groups neurons by how broadly they respond, regardless of what they detect.

ASJ is also activated by most odorants at permissive thresholds, but it never reaches the deterministic vertex, since it does not respond to the pyrazines and is inhibited by 2-butanone (Fig.~\ref{fig:neurons-pos}b). Its privative share decreases with $\varphi$ and grows again beyond $\varphi\approx 0.45$, driven by the strongest responses of the dataset, concentrated on alcohols; accordingly, ASJ is the last neuron retained in the lattices at the most stringent threshold~\cite{reyner2026nn}.

ASK represents the narrowly tuned neurons (Fig.~\ref{fig:neurons-pos}c). It is only weakly activated, essentially by diacetyl and geraniol: at permissive thresholds its presence distinguishes concepts and it lies near the $\VIp$ vertex, and once its strongest response is exceeded ($\varphi\approx 0.37$) it joins the path of the non-responding neurons. ADF, ADL, ASG and ASI follow the same pattern and drop out between $\varphi\approx0.24$ (ADL) and $0.58$ (ASI); they are mainly known for sensing pheromones and other cues~\cite{ferkey2021}, and volatile odorants recruit them only weakly~\cite{lin2023}. AWC, finally, follows the path of a non-responding neuron (Fig.~\ref{fig:neurons-pos}d), not because it is insensitive to the odorants but because it responds with the opposite sign: AWC is inhibited by every odorant of the panel~\cite{lin2023}, as expected from its characteristic inhibition upon odour presentation~\cite{chalasani2010,kato2014}.

\begin{figure}[h]
\centering
\begin{subfigure}[t]{0.32\linewidth}
    \centering
    \includegraphics[width=\linewidth]{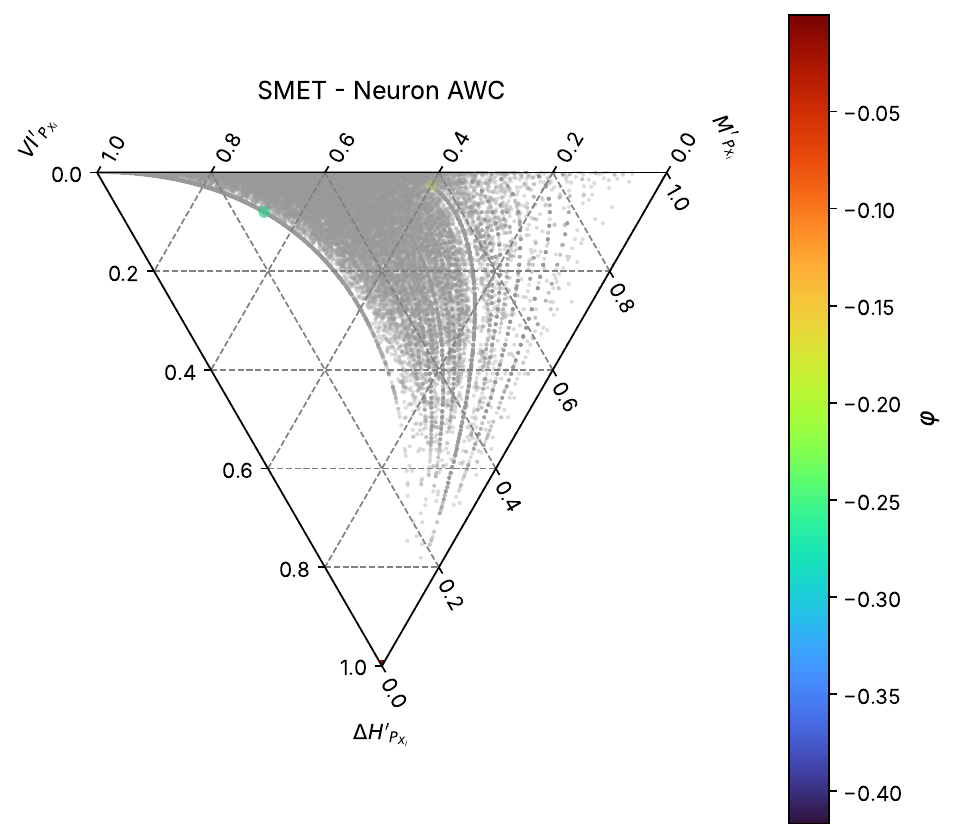}
    \caption{AWC.}
\end{subfigure}\hfill
\begin{subfigure}[t]{0.32\linewidth}
    \centering
    \includegraphics[width=\linewidth]{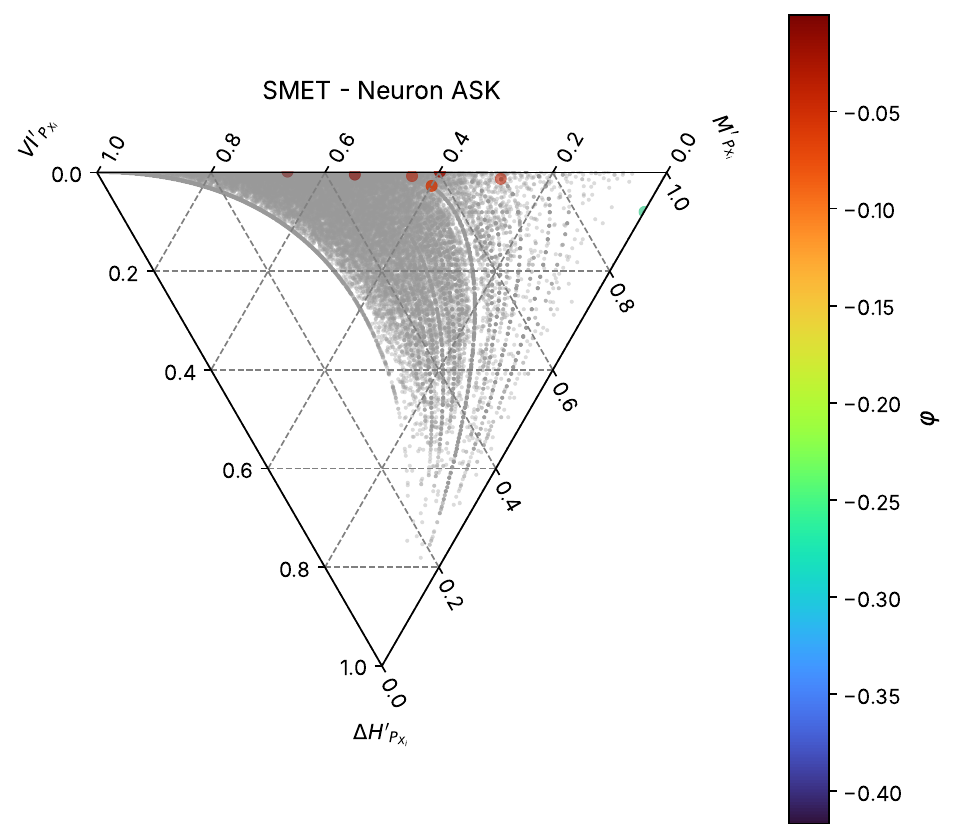}
    \caption{ASK.}
\end{subfigure}\hfill
\begin{subfigure}[t]{0.32\linewidth}
    \centering
    \includegraphics[width=\linewidth]{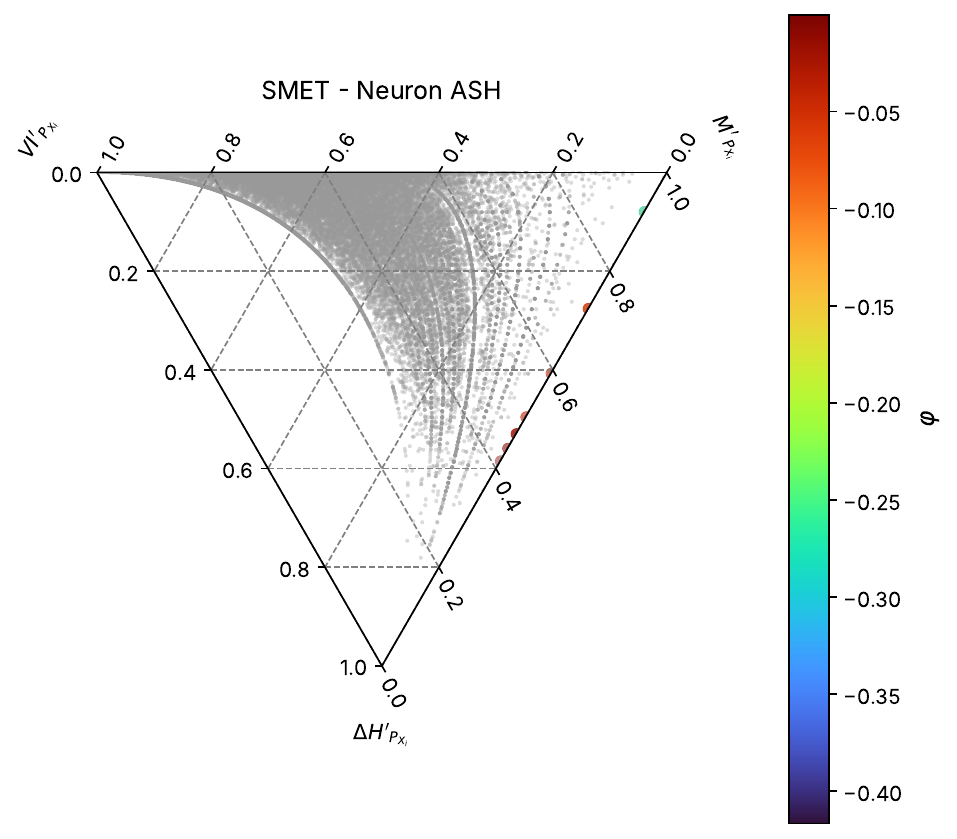}
    \caption{ASH.}
\end{subfigure}
\caption{Neuron-specific SMET trajectories of the averaged worm at $10^{-4}$ for inhibitory responses, $\varphi<0$. Colour encodes $\varphi$. Grey: random-context locus of single $23\times11$ Bernoulli contexts.}\label{fig:neurons-neg}
\end{figure}

\paragraph{Inhibitory responses.}
For $\varphi<0$, the contexts record which odorants inhibit each neuron at least as strongly as $|\varphi|$ (Fig.~\ref{fig:neurons-neg}; the remaining neurons are shown in Additional file~1: Figs.~S8 and~S9). AWC, inhibited by every odorant, labels the top concept over the whole range of weak inhibition and lies on the deterministic vertex~\cite{reyner2025ijcnn,reyner2026nn}; beyond $\varphi\approx -0.15$ it moves to the upper edge with a large privative share, because it remains inhibited by most odorants while the other neurons are not, so the inhibitory hierarchy is organized around it. ASK, ASJ, ADF, ADL and ASG, inhibited by a few odorants, carry some privative information close to $\varphi=0$ and then join the path of the non-inhibited neurons, which ASH, AWA, AWB, ASE and ASI follow throughout. Together, activation and inhibition classify the sensory neurons by the breadth and the polarity of their responses.

\paragraph{Comparison with margin-preserving contexts.}

\begin{figure}[h]
\centering
\includegraphics[width=\linewidth]{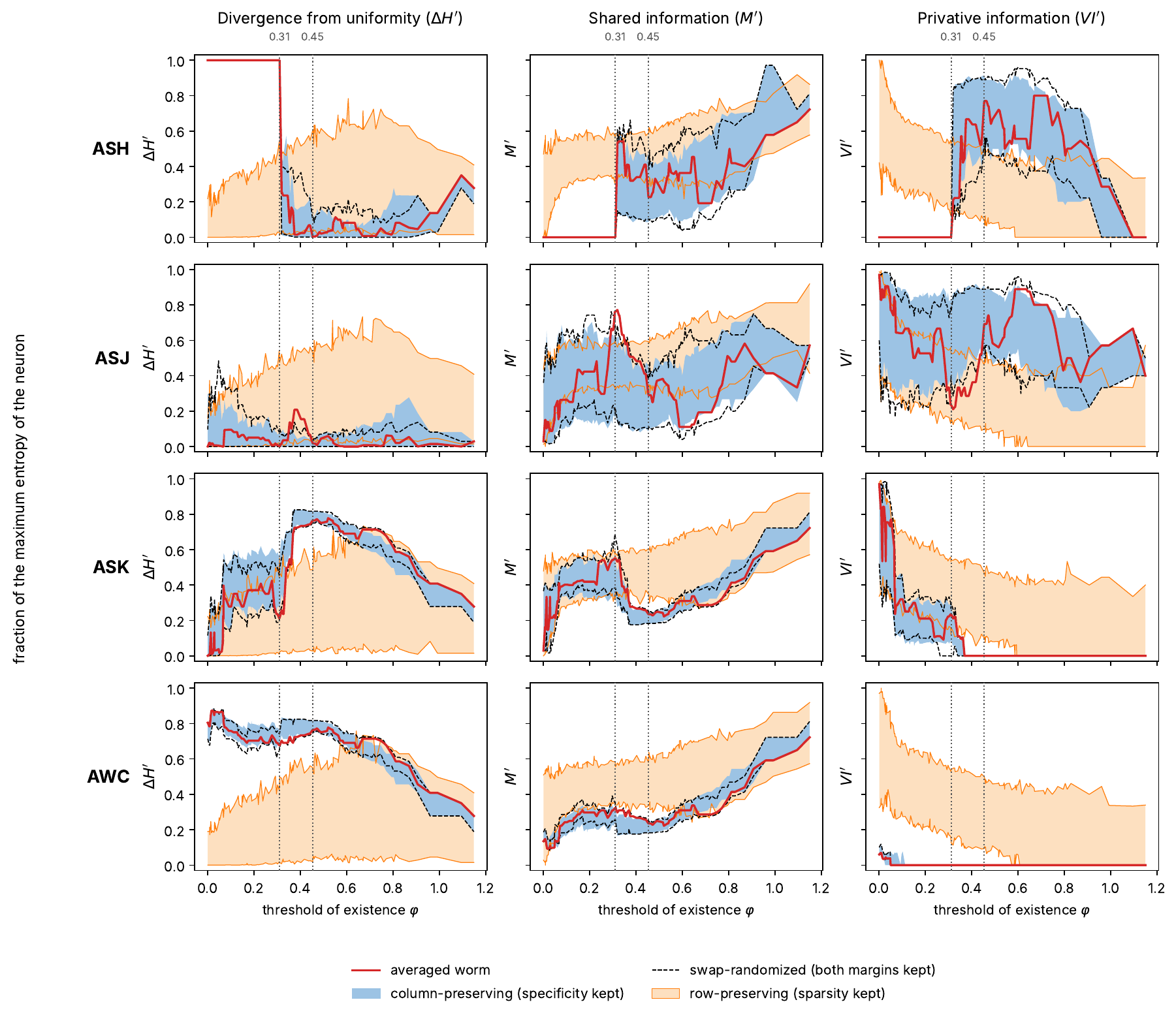}
\caption{SMET coordinates of ASH, ASJ, ASK and AWC in the averaged worm at $10^{-4}$ for $\varphi\ge0$ (red), as fractions of the maximum entropy of each neuron. Bands: central 95\% of 200 column-preserving (blue), row-preserving (orange) and swap-randomized (dashed lines) contexts per threshold. Dotted lines: thresholds of the lattices in Fig.~\ref{fig:lattices-asj}.}\label{fig:neurons-margins}
\end{figure}

All these trajectories lie inside the region that the closure leaves reachable for contexts of this size, so their differences are not imposed by FCA but reflect how each neuron responds to the odorants. To identify whether it is the specificity of each neuron, the sparseness of the odorants or the specific pairing of odorants and neurons that shapes each trajectory, 200 contexts of each margin-preserving kind were generated from the context of the averaged worm at every $\varphi$, and each SMET coordinate is plotted against $\varphi$ together with the central 95\% band of each kind of random context (Fig.~\ref{fig:neurons-margins}).

The observed trajectories stay inside the column-preserving band at almost every threshold, whereas the row-preserving band lies far from them: a neuron of random specificity hardly ever responds to every odorant, as ASH does at permissive thresholds, or carries no privative information, as AWC does. Keeping odorant sparsity as well adds almost nothing, and the same holds for the remaining neurons and for inhibition (Additional file~1: Figs.~S10--S12). The informational structure of each neuron is therefore set mainly by its specificity, that is, by how many odorants activate or inhibit it at each threshold, which is why the SMET identifies the type of each neuron at a glance.

\begin{figure}[h]
\centering
\begin{subfigure}[t]{0.49\linewidth}
    \centering
    \includegraphics[width=\linewidth]{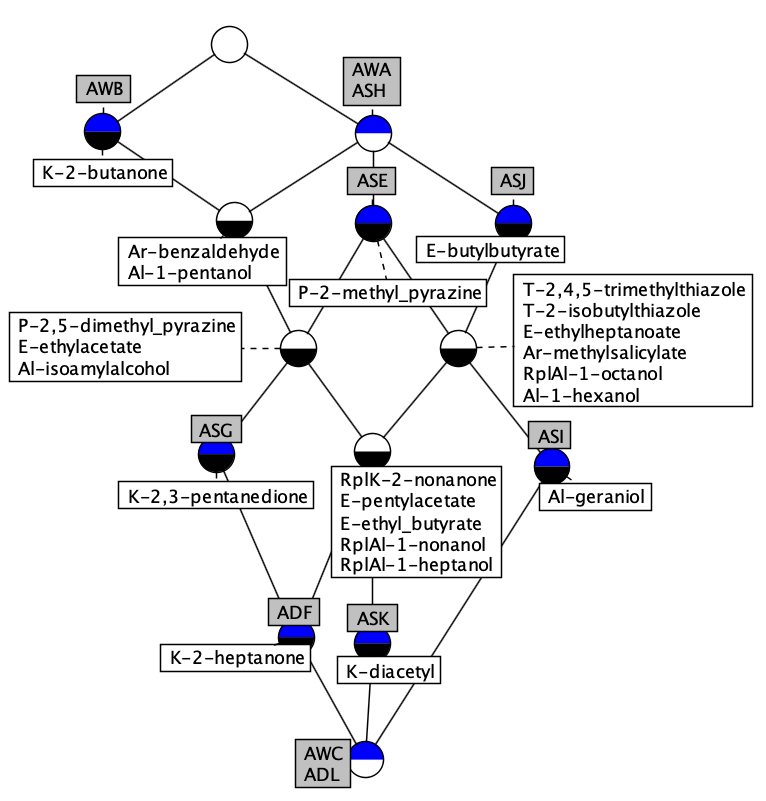}
    \caption{$\varphi = 0.311$.}
\end{subfigure}\hfill
\begin{subfigure}[t]{0.49\linewidth}
    \centering
    \includegraphics[width=\linewidth]{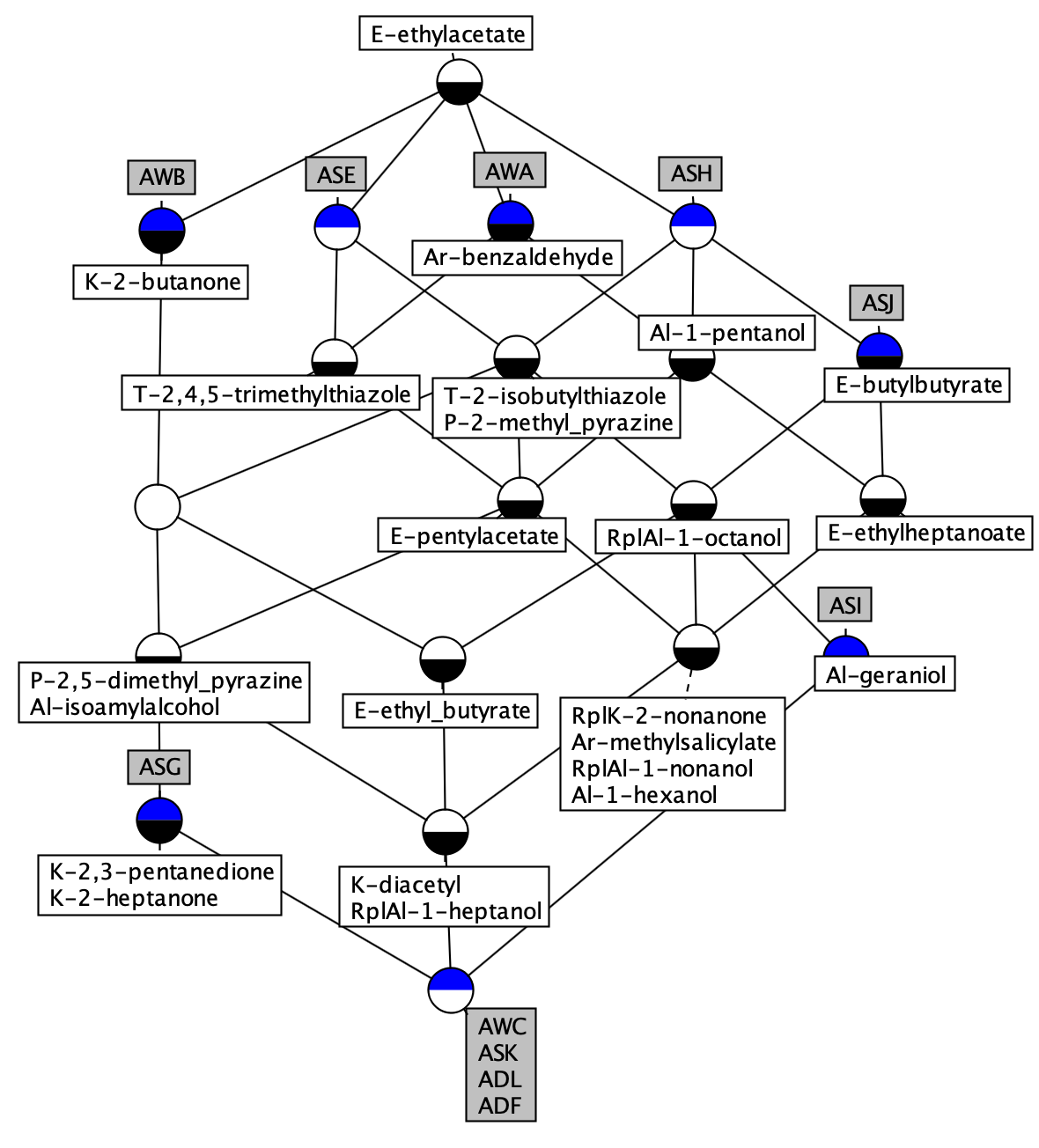}
    \caption{$\varphi = 0.454$.}
\end{subfigure}
\caption{Concept lattices at $10^{-4}$ at the beginning and the end of the range in which ASJ departs from the margin-preserving contexts. Reading conventions are given in Additional file~1: Section~S2.}\label{fig:lattices-asj}
\end{figure}

The only clear departures appear between $\varphi\approx 0.31$ and $0.45$. In this range ASJ, and to a lesser extent AWA, ADF and ASG, share more information with the other neurons than their specificity predicts. Since neither specificity nor sparsity explains these departures, they must come from semanticity, that is, from which odorants activate which neurons, which is precisely what the lattices make explicit (Fig.~\ref{fig:lattices-asj}).

At $\varphi = 0.311$ (Fig.~\ref{fig:lattices-asj}a), the broadly tuned neurons occupy the upper part of the lattice and the narrowly tuned neurons lower positions with highly selective relations. AWA and ASH share the same extent, and ASJ is introduced directly below them: every odorant that activates ASJ also activates AWA and ASH. Its extent contains the four repulsive odorants and the straight-chain alcohols from 1-hexanol to 1-nonanol, and three narrowly tuned neurons, ASK, ASI and ADF, are in turn introduced below it. The presence of ASJ in a concept thus implies that of AWA and ASH, so its information is largely shared. At more permissive thresholds this nesting is expected from specificity alone, since the broadly tuned neurons respond to almost every odorant; from $\varphi\approx0.31$ they lose odorants but the nesting persists, and the SMET departs from the bands.

At $\varphi = 0.454$ (Fig.~\ref{fig:lattices-asj}b), the representation is sparser still. The broadly tuned neurons no longer share their extents: AWA and ASH are now separated, and ASJ is introduced only below ASH. The lattice becomes wider, with more concepts than at $\varphi = 0.311$ despite its lower density. Repulsive odorants still share ASE, ASH and ASJ, so semanticity remains embedded in the lattice, but the hierarchy of $\varphi = 0.311$ has been replaced by overlapping combinations: the presence of ASJ becomes much less predictable from that of the other neurons, its privative information rises again and its trajectory returns to the bands. The triangles thus point to the thresholds where the information structure departs from what the margins explain, and the lattices show which odorants and neurons are responsible.

%% Results: odorants
%% Part of main.tex, included with \input.

\subsection{Odorant-specific information trajectories}\label{sec:odorants}

The analysis was repeated on the extents of the averaged worm at $10^{-4}$. An odorant belongs to the extent of a concept when it activates every neuron of its intent, so its position depends not only on how many neurons it activates, but on which ones, and on whether other odorants activate the same ones. Two odorants that activate the same neurons belong to exactly the same extents and lie on the right edge with entirely shared information: they are indistinguishable to the worm at that threshold. Only an odorant whose combination of neurons is not shared by any other can carry privative information. Since these combinations are built from only eleven neurons, mostly from the same few broadly tuned ones, most odorant trajectories stay on or close to the right edge and leave it only at the thresholds at which an odorant acquires a combination of its own.

\paragraph{Excitatory responses.}
For $\varphi\ge0$, the trajectories sort the 23 odorants into three types (Fig.~\ref{fig:odorants-pos}; the remaining odorants are shown in Additional file~1: Figs.~S15--S17):
\begin{figure}[h]
\centering
\begin{subfigure}[t]{0.32\linewidth}
    \centering
    \includegraphics[width=\linewidth]{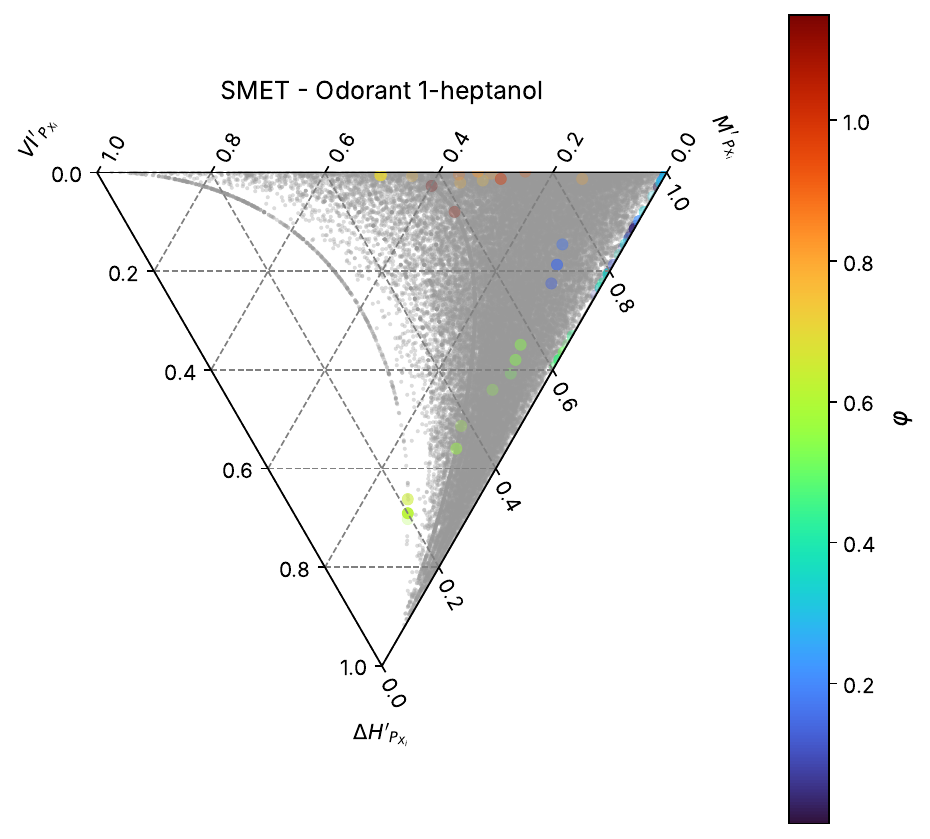}
    \caption{1-heptanol.}
\end{subfigure}\hfill
\begin{subfigure}[t]{0.32\linewidth}
    \centering
    \includegraphics[width=\linewidth]{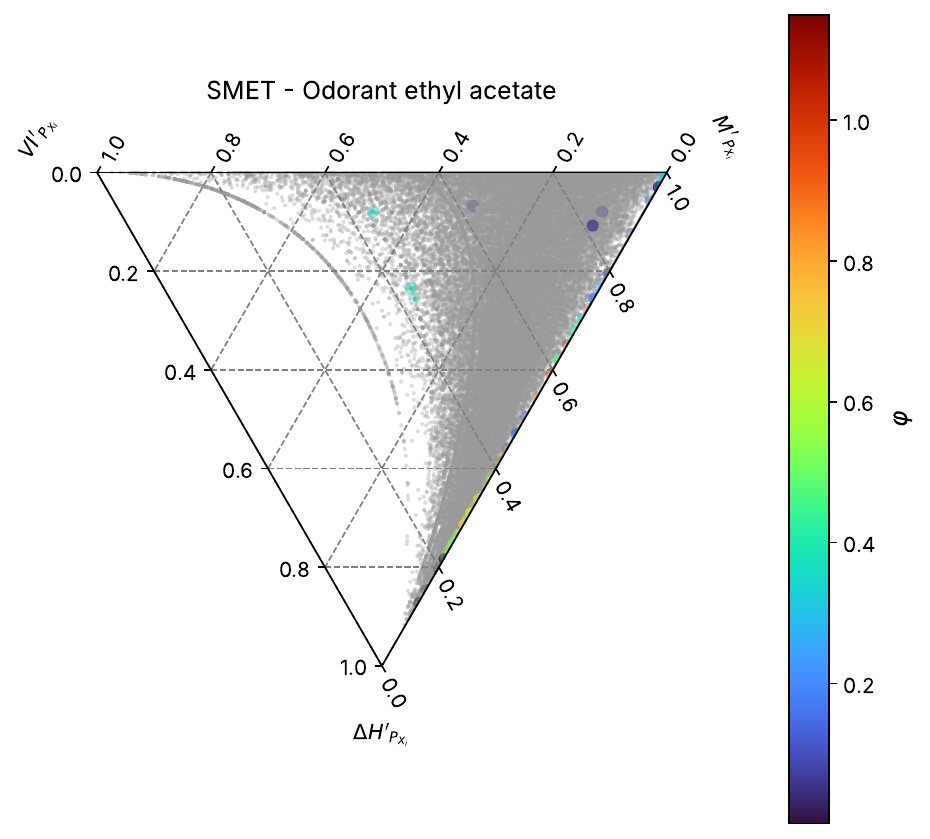}
    \caption{Ethyl acetate.}
\end{subfigure}\hfill
\begin{subfigure}[t]{0.32\linewidth}
    \centering
    \includegraphics[width=\linewidth]{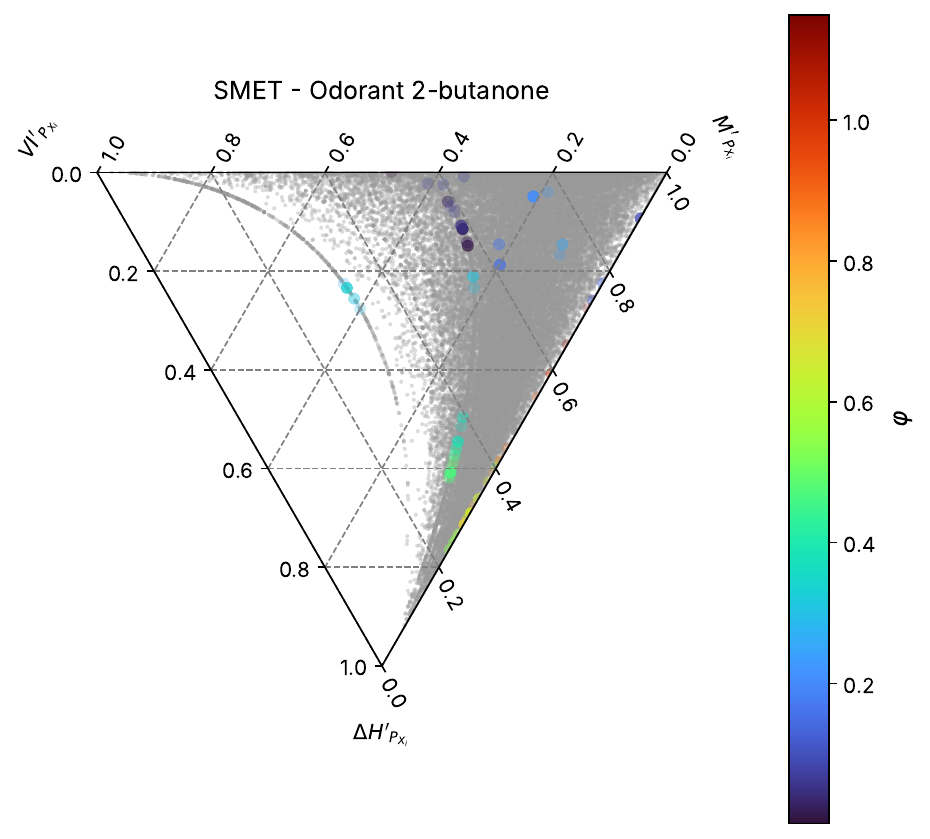}
    \caption{2-butanone.}
\end{subfigure}
\caption{Odorant-specific SMET trajectories of the averaged worm at $10^{-4}$ for $\varphi\ge0$. Grey: random-context locus of single $23\times11$ Bernoulli contexts.}\label{fig:odorants-pos}
\end{figure}
\begin{itemize}
\item \emph{Odorants distinguished at stringent thresholds}: 1-heptanol, 1-octanol, 1-nonanol, ethyl butyrate, pentyl acetate, methyl salicylate and 2,5-dimethyl pyrazine share their neurons with other odorants over most of the sweep and acquire a combination of their own only when the weaker responses have been removed.
\item \emph{Odorants that are rarely distinguished}: ethyl acetate, 1-hexanol, butyl butyrate, ethyl heptanoate, 2-nonanone, 2-isobutylthiazole and 2,4,5-trimethylthiazole carry privative information only in short ranges of the threshold.
\item \emph{Odorants distinguished at intermediate thresholds}: 2-butanone, diacetyl, 2-heptanone, benzaldehyde, 2,3-pentanedione, isoamyl alcohol, 1-pentanol, geraniol and 2-methyl pyrazine activate a combination of neurons of their own before their responses fade.
\end{itemize}

1-heptanol represents the first type (Fig.~\ref{fig:odorants-pos}a). Over most of the sweep it activates the same broadly tuned neurons as other repulsive odorants and some esters, so its point moves along the right edge; beyond $\varphi\approx0.67$ only the strongest responses survive, and those of 1-heptanol, which include the strongest of the dataset, give it a combination that no other odorant shares, so it jumps to the upper edge. Ethyl acetate represents the second type (Fig.~\ref{fig:odorants-pos}b): its strongest response is the weakest of the panel, it activates the same neurons as other odorants at most thresholds, and beyond $\varphi\approx0.45$ it activates no neuron. 2-butanone represents the third type (Fig.~\ref{fig:odorants-pos}c): it is distinguishable at almost every threshold below $\varphi\approx0.5$, being represented by combinations of ASE, ASH and AWB and, from $\varphi\approx0.4$, by AWB alone. Five odorants of this type, 2-butanone, diacetyl, benzaldehyde, 2,3-pentanedione and isoamyl alcohol, are classical attractants sensed by AWC or AWA~\cite{ferkey2021}. Valence does not partition the lattices, but it seems to be reflected in the thresholds at which odorants become distinguishable: most attractants acquire combinations of their own at intermediate thresholds, whereas the repulsive alcohols do so only through their strongest responses.

\paragraph{Inhibitory responses.}
For $\varphi<0$, almost every odorant inhibits AWC and few other neurons, so the odorants differ mainly in whether they inhibit a neuron that the others do not (Additional file~1: Figs.~S13, S18 and~S19). Twelve odorants inhibit only AWC, so their information is entirely shared at every threshold, whereas 2-butanone, the only odorant that inhibits ASJ~\cite{lin2023}, has a combination of its own and a substantial privative share between $\varphi\approx-0.17$ and $-0.05$, the odorant-side counterpart of the mixed polarity of ASJ.

\begin{figure}[h]
\centering
\includegraphics[width=\linewidth]{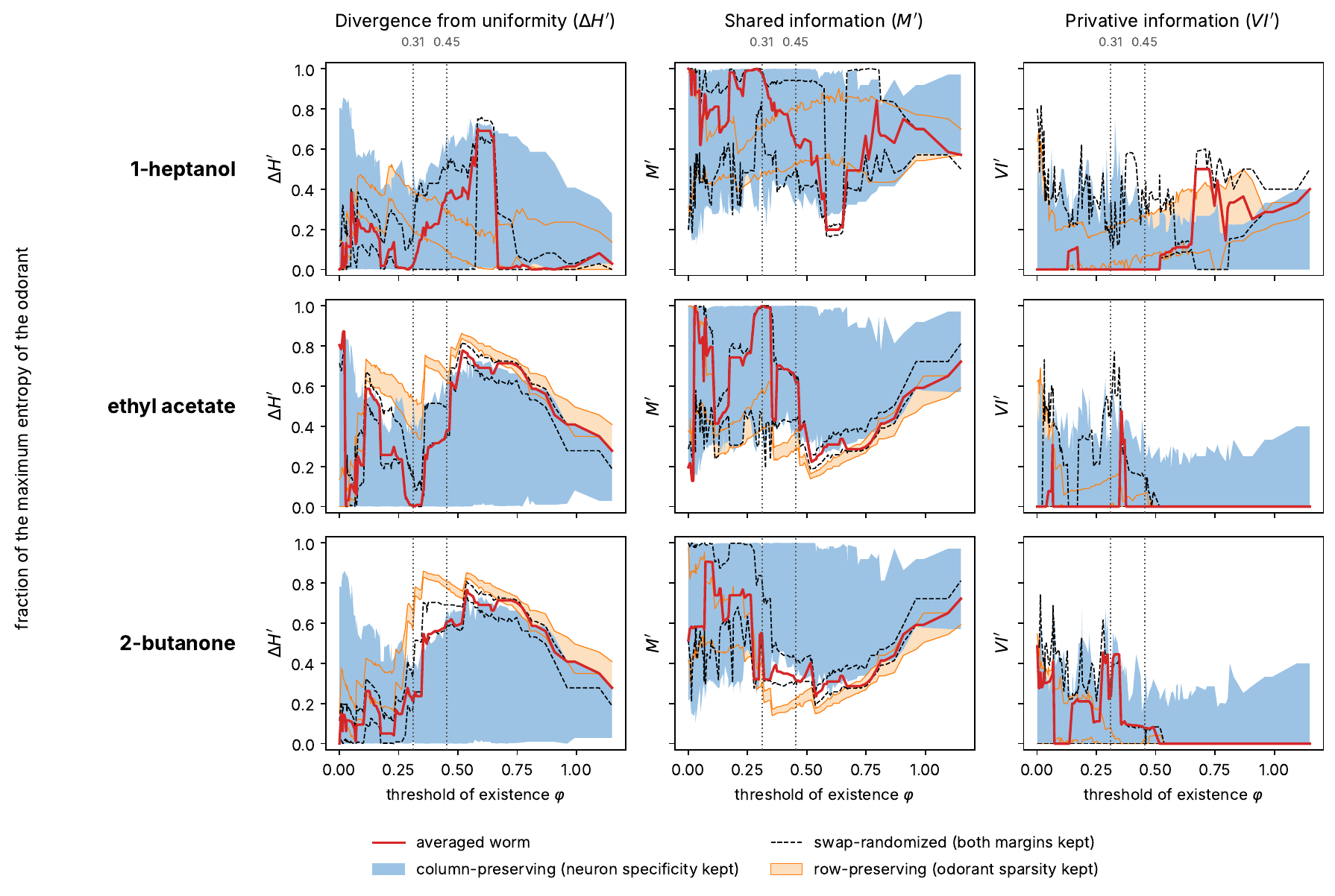}
\caption{SMET coordinates of 1-heptanol, ethyl acetate and 2-butanone in the averaged worm at $10^{-4}$ for $\varphi\ge0$ (red), as fractions of the maximum entropy of each odorant. Bands as in Fig.~\ref{fig:neurons-margins}. Dotted lines: thresholds of the lattices in Fig.~\ref{fig:lattices-asj}.}\label{fig:odorants-margins}
\end{figure}

\paragraph{Comparison with margin-preserving contexts.}
By analogy with the neurons, the trajectory of each odorant could be expected to depend on its own margin, its sparsity. That is not the case (Fig.~\ref{fig:odorants-margins}). The row-preserving band, which keeps the sparsity of each odorant, often lies away from the observed trajectory, whereas the column-preserving band, which keeps the specificity of the neurons, contains it at almost every threshold; keeping odorant sparsity as well, in the swap-randomized contexts, only narrows the band around the data. The same holds for the remaining odorants and for inhibition (Additional file~1: Figs.~S14 and~S20--S23). An odorant that activates the right number of neurons, but neurons chosen at random, is placed in the wrong region of the triangle; an odorant that activates neurons of the right specificity is placed in the right one.
With only eleven pairs of sensory neurons, a few of them responding to most of the panel, different odorants often converge onto the same combination of neurons, and whether an odorant has an informational identity of its own is decided by how broadly the neurons that respond to it are tuned, rather than by the odorant itself. The neurons thus shape the informational structure on both sides of the relation: they determine not only what each neuron conveys, but also which odorants the worm can distinguish at the sensory periphery. The few departures from the bands appear in the same range as for the neurons, between $\varphi\approx0.31$ and $0.45$, and correspond to the pairings visible in Fig.~\ref{fig:lattices-asj}a: 2-butanone is the only odorant represented by AWB alone, diacetyl the only one that activates ASK, and benzaldehyde activates exactly the same neurons as 1-pentanol. These departures are the odorant-side view of the same semantic organization that made ASJ depart from the bands.

%% Results: population
%% Part of main.tex, included with \input.

\subsection{Population-level information trajectories}\label{sec:population}

\begin{figure}[h]
\centering
\includegraphics[width=\linewidth,trim=0 1cm 0 2cm,clip]{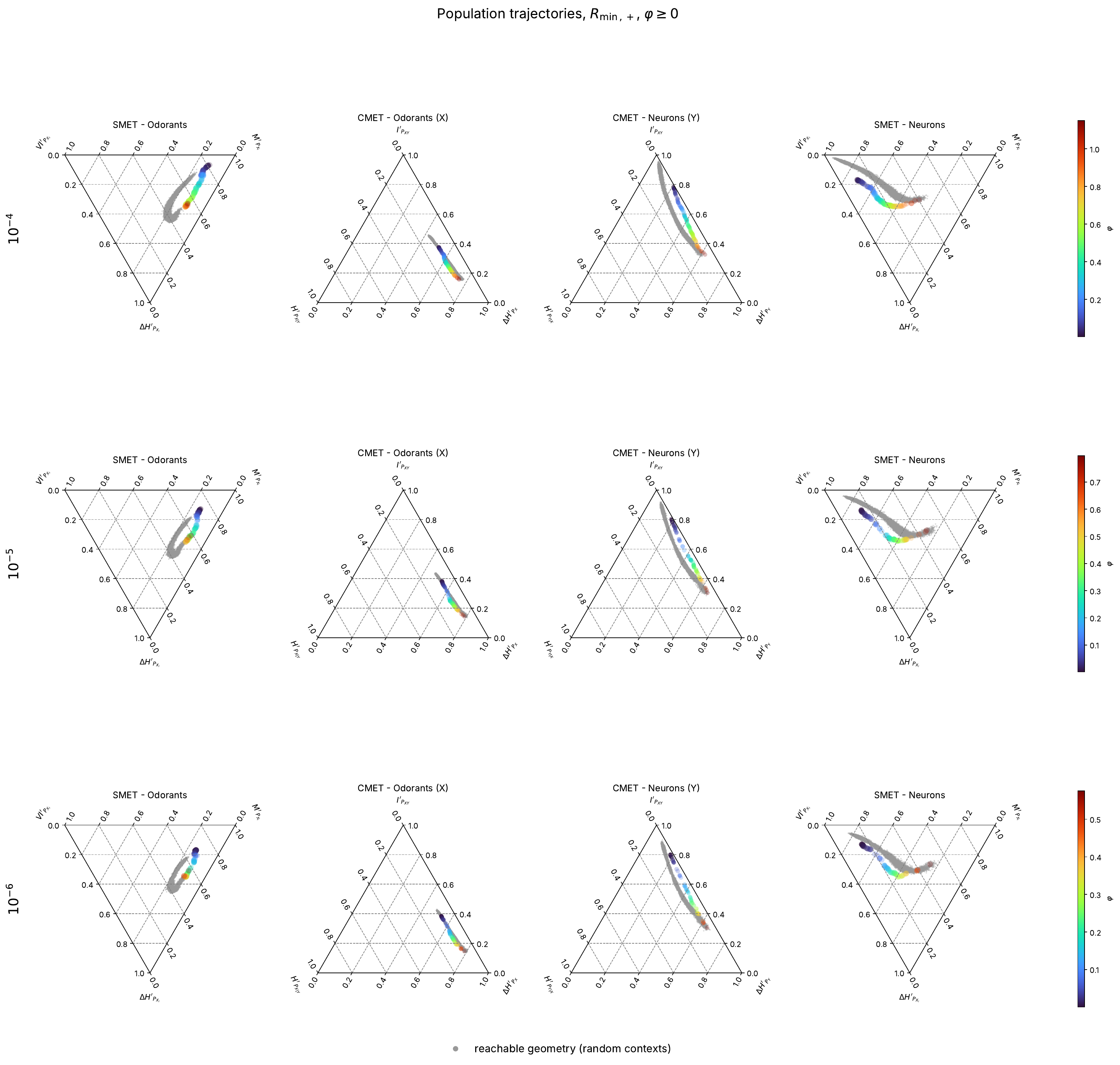}
\caption{Population entropy-triangle trajectories at $10^{-4}$, $10^{-5}$ and $10^{-6}$ (rows), $\varphi\ge0$. From left to right: SMET of the odorants (source), CMET on the source side ($X$), CMET on the destination side ($Y$) and SMET of the neurons (destination). Colour encodes $\varphi$. Grey: random-context locus of ensembles with the density and inter-worm consistency of the data at each threshold.}\label{fig:population}
\end{figure}

At the population level, the averaged and virtual worms are pooled at each threshold, and each point of the triangles summarizes the whole sensorium. Figure~\ref{fig:population} gives the global picture across the three concentrations, together with the random-context locus of each, made of ensembles with the same number of contexts, density and consistency between worms as the data at every threshold. All the trajectories lie close to their random-context locus, but none coincides with it. This displacement measures how the worm differs from a random population of the same density and variability.
The displacement has a biological origin in the heterogeneous tuning of the sensory neurons, set by the chemoreceptors that each of them expresses~\cite{ferkey2021}: a few neurons respond to almost every odorant of the panel, and several others to very few. As a consequence, the same combinations of neurons recur across odorants, and the contexts of the worms contain far fewer concepts than random contexts of the same density, several times fewer at permissive thresholds. At each level of activation the worm thus works with a reduced \emph{vocabulary} of odorant--neuron configurations. The four triangles suggest that this vocabulary makes the representation robust and reproducible at each level of activation, while the graded nature of the responses provides discrimination across levels. The detailed analysis is presented for $10^{-4}$ (top row of Fig.~\ref{fig:population}; enlarged in Additional file~1: Fig.~S24).

\paragraph{Odorant-side SMET.}
Three features stand out. First, odorant information is strongly redundant: the trajectory remains in the region dominated by shared information over the whole sweep, much closer to the $\Mp$ vertex than the random-context locus, because many odorants activate the same combination of neurons. Second, the privative component is stable, and the trajectory runs approximately parallel to the right edge: at every threshold up to $\varphi\approx0.8$, about ten odorants have a combination of neurons of their own in the averaged worm, while the number of odorants that still activate neurons falls from 23 to about ten. These are not the same odorants at every threshold. Third, part of the information becomes unrealized as odorants stop activating any neuron, but the unrealized fraction never exceeds about a third

\begin{figure}[h]
\centering
\begin{subfigure}[t]{0.49\linewidth}
    \centering
    \includegraphics[width=\linewidth]{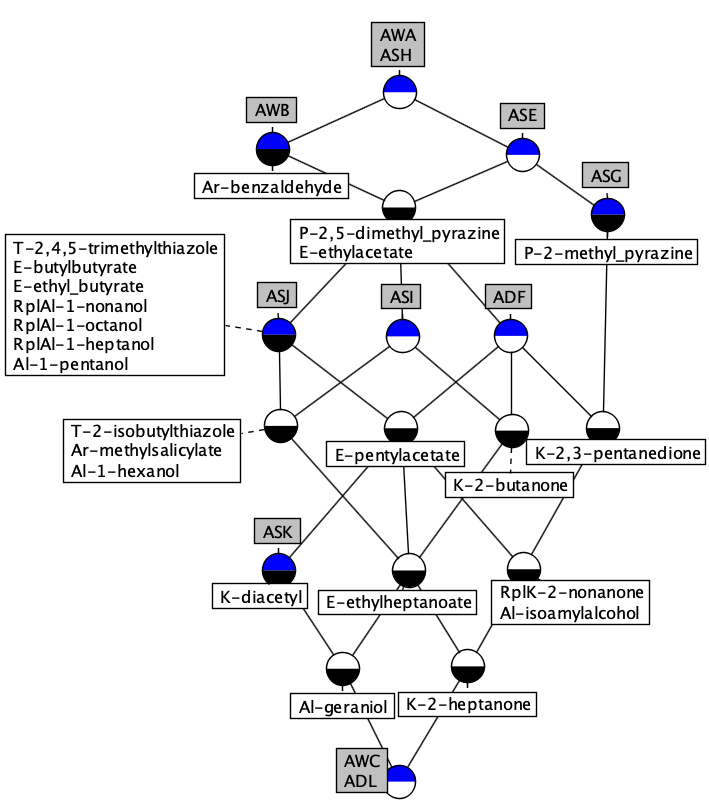}
    \caption{$\varphi\approx0.15$.}
\end{subfigure}\hfill
\begin{subfigure}[t]{0.49\linewidth}
    \centering
    \includegraphics[width=\linewidth]{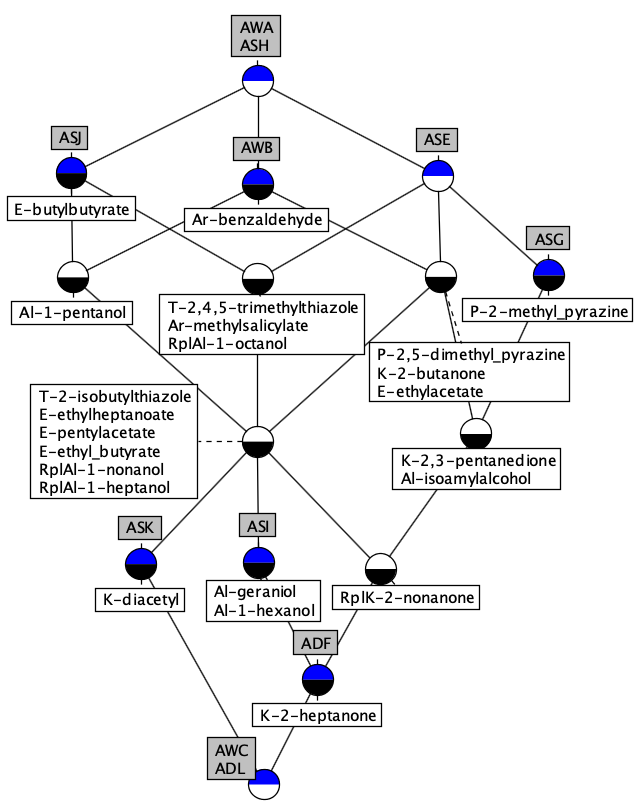}
    \caption{$\varphi\approx0.25$.}
\end{subfigure}
\caption{Concept lattices at $10^{-4}$ bracketing the first window in which the population departs from the swap-randomized contexts.}\label{fig:lattices-window1}
\end{figure}

The second observation has an important biological reading. At any single level of activation, the vocabulary of the worm is not large enough to tell all the odorants apart, but across levels the same neurons make different distinctions. Each of the five lattices presented in this study leaves several groups of odorants with the same combination of neurons, between 10 and 29 pairs of indistinguishable odorants depending on the threshold, but the combination of them is enough to tell every odorant apart: for example, combinning those at $\varphi\approx0.25$ and $0.454$ (Figs.~\ref{fig:lattices-window1}b and~\ref{fig:lattices-asj}b). 
With the level of response as a third dimension, each odorant can be identified by the sequence of groups it belongs to across levels. The concept lattices can thus be understood as coexisting perception maps, each describing the odour environment at one level of activation.

\paragraph{Odorant-side CMET.}
About one tenth of the odorant information is overlooked by the neuronal description, and this fraction barely changes along the sweep. Within a single context nothing can be overlooked, since every combination of neurons identifies exactly one group of odorants and the CMET lies on its right edge (Fig.~\ref{fig:bernoulli-cmet}a,b). Overlooked information appears only when the worms are pooled, and it measures how often the same combination of neurons is evoked by different groups of odorants in different virtual worms. This fraction being small means that the odorants evoking a given combination of neurons are largely the same from one virtual worm to another, even though each of them combines responses recorded in different animals: the stereotypy of the \celegans{} nervous system appears to extend to its sensory responses.

The transmitted fraction is maximal at permissive thresholds and decreases monotonically as $\varphi$ increases. At permissive thresholds it lies below the random-context locus: a random population with the same density and the same variability across worms would transmit more of the odorant information at a single threshold. This is the informational side of the reduced vocabulary described above: since many odorants evoke the same combination of neurons, fewer distinctions are available at any single level of activation. It does not mean that the worm conveys less about its environment, because the distinctions missing at one level are made at others, and across levels no two odorants share the same combination of neurons.

\paragraph{Neuron-side CMET.}
On the destination side, the conditional entropy is the hallucinated information: the part of the neuronal description that the odorants do not support. As with overlooked information, nothing can be hallucinated within a single context, where every group of odorants identifies exactly one combination of neurons; hallucinated information appears only when the worms are pooled, and it measures how often the same group of odorants evokes different combinations of neurons in different virtual worms. The trajectory runs very close to the right edge, closer than the random-context locus. A random population with this variability would thus produce many combinations of neurons that no odorant explains, whereas in the worm a given odorant evokes largely the same combination of neurons from one virtual worm to another. The tuning of the sensory neurons keeps their responses within combinations tied to the stimuli, so that their collective description is more reliable than their individual responses.

As $\varphi$ increases, the trajectory moves down along the right edge towards the deterministic vertex: the received fraction decreases and the unrealized fraction grows. This is the destination-side counterpart of the decrease in transmission on the source side, since as some odorants stop activating any neuron and some neurons stop responding, the odorants send less information and the neurons receive less. The hallucinated fraction increases only slightly at stringent thresholds, where whether a response exceeds the threshold depends more on the particular virtual worm. Even so, the activity of the sensory neurons remains anchored to the odorants at every level of activation.

\paragraph{Neuron-side SMET.}
The trajectory starts close to the $\VIp$ vertex: when weak responses count, almost every neuron, including the narrowly tuned ones, responds to some odorants in a way that the others do not. It lies below the random-context locus, closer to the deterministic vertex, because a random population of the same density would consist of neurons of intermediate breadth, whereas the worm has neurons at both extremes. Broadly tuned neurons signal that an odorant is present, whatever it is, and narrowly tuned ones signal specific odorants; this division of labour between \emph{detection} and \emph{identification} is the neuronal counterpart of the reduced vocabulary. The trajectory changes direction around $\varphi\approx0.6$: up to that point it moves towards the deterministic vertex as the narrowly tuned neurons fall silent, and from then on only the broadly tuned neurons respond and the trajectory points towards the $\Mp$ vertex, as these neurons increasingly respond to the same strong odorants.

This progression suggests an allocation of coding resources: weaker responses are encoded through distinct contributions of many neurons, which supports finer distinctions, whereas stronger responses, such as those to the repulsive alcohols, are encoded through information shared by AWA, AWB, ASH, ASE and ASJ. Since partially redundant pathways preserve reliable transmission in the mechanosensory escape circuit~\cite{he2026}, we hypothesize that redundancy helps preserve salient information while privative information supports finer distinctions.

\begin{figure}[h]
\centering
\includegraphics[width=\linewidth]{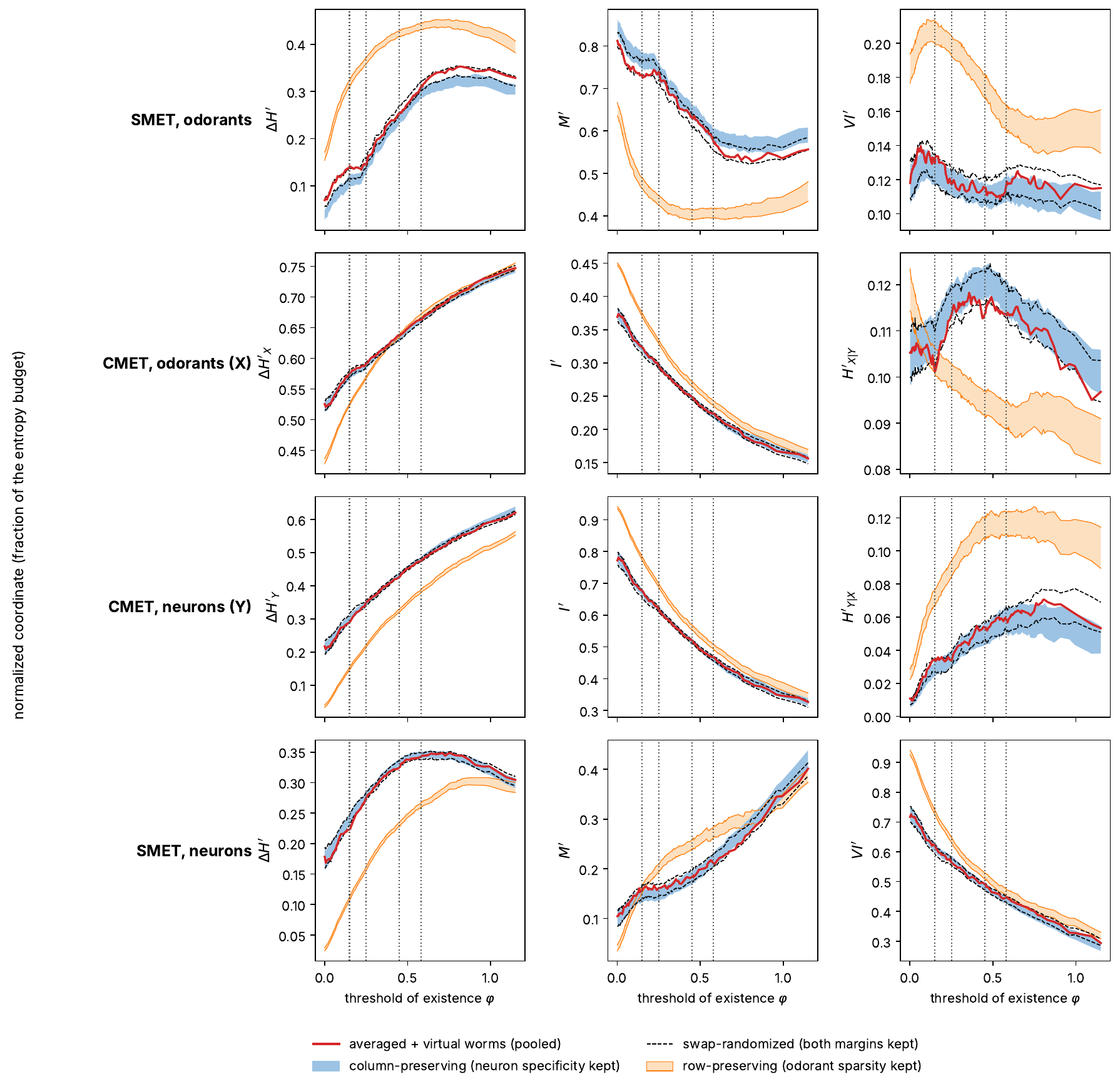}
\caption{Population coordinates of the four triangles at $10^{-4}$ for positive responses (red), pooling the averaged and virtual worms, against the central 95\% of column-preserving (blue), swap-randomized (dashed lines) and row-preserving (orange) contexts, with every worm randomized independently. Rows: odorant SMET, odorant side of the CMET, neuron side of the CMET and neuron SMET. Dotted lines mark the lattices at $\varphi\approx0.15$, $0.25$, $0.45$ and $0.58$.}\label{fig:population-margins}
\end{figure}

\paragraph{Comparison with margin-preserving contexts.}
Each worm was randomized independently, so that every reference pools as many contexts as the data (Fig.~\ref{fig:population-margins}). Row-preserving contexts, which keep only the sparsity of each odorant, remain far from the data in every coordinate. Column-preserving contexts, which keep only the specificity of each neuron, already follow the data closely, and swap-randomized contexts, which keep both, reproduce them almost exactly; the latter two differ only on the odorant SMET, where odorant sparsity is also needed. The specificity of the neurons is thus still enough to shape the informational structure of the population.

\begin{figure}[h]
\centering
\includegraphics[width=0.6\linewidth]{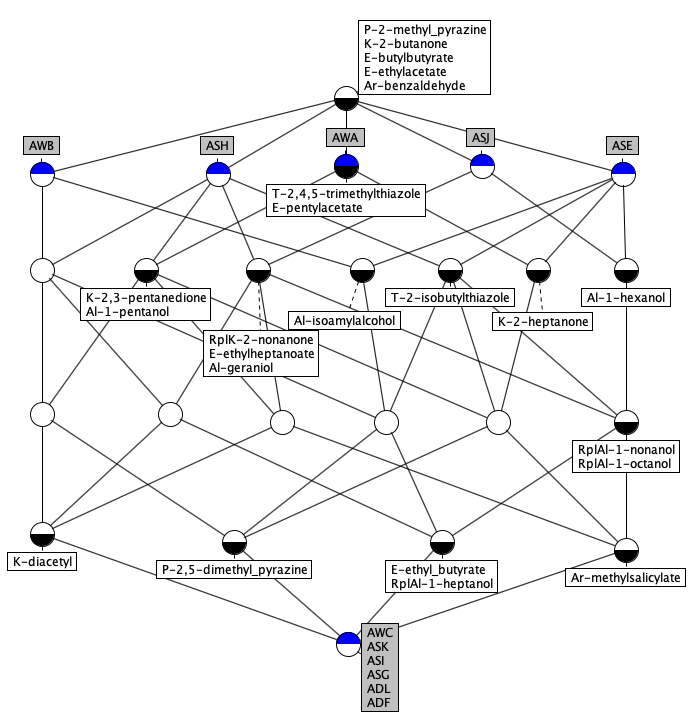}
\caption{Concept lattice at $10^{-4}$ and $\varphi\approx0.58$. All the narrowly tuned neurons have joined AWC at the bottom concept, and the odorants are described only through combinations of AWA, AWB, ASE, ASH and ASJ.}\label{fig:lattice058}
\end{figure}

The thresholds where the data depart from the swap-randomized contexts single out the lattices in which semanticity plays its largest role. These departures are small, but they gather in two windows on the odorant side of the CMET, between $\varphi\approx0.13$ and $0.22$ and between $\varphi\approx0.44$ and $0.55$. Both coincide with the ranges in which the narrowly tuned neurons give their last responses, ADL and ADF in the first and ASG and ASI in the second. Since each virtual worm goes through these changes at slightly different thresholds, the windows are best described by the lattices that bracket them: those at $\varphi\approx0.15$ and $0.25$ (Fig.~\ref{fig:lattices-window1}) for the first, and those at $\varphi\approx0.45$ (Fig.~\ref{fig:lattices-asj}b) and $0.58$ (Fig.~\ref{fig:lattice058}) for the second.

At $\varphi\approx0.15$, the broadly tuned neurons form the upper part of the lattice and separate only a few odorants on their own, whereas the lower half is built by the narrowly tuned neurons in combination: of the nine odorants with a combination of their own, seven owe it to these neurons. At $\varphi\approx0.25$, only three of seven still do, so the first window spans the loss of the distinctions that the narrowly tuned neurons provide by responding together. At $\varphi\approx0.45$, ASG and ASI are the last narrowly tuned neurons that still respond, and at $\varphi\approx0.58$ (Fig.~\ref{fig:lattice058}) all of them have joined AWC at the bottom concept. The odorants that still respond are then described only by AWA, AWB, ASE, ASH and ASJ, which combine almost freely, generating 24 of the 32 possible combinations of five neurons; within this combinatorial code, the four repulsive odorants all recruit ASH and ASJ together. The second window thus marks the transition to a lattice built only from the broadly tuned neurons.
\paragraph{Inhibitory responses.}
Activation and inhibition are strongly asymmetric in the sensory neurons of \celegans{}: most neurons respond to odorants with excitation and only some with inhibition~\cite{lin2023}, and inhibitions are weaker, reaching only $\varphi\approx-0.42$ against $\varphi\approx1.15$ for activation. The inhibitory contexts are therefore much sparser and organized around AWC, and the population trajectories reflect this (Additional file~1: Figs.~S25 and~S26). Odorant information is mostly shared, transmission is lower than for activation and falls to about 0.2 at the strongest inhibitions, and the hallucinated information remains below the random-context locus: inhibition says much less about the identity of the odorant, although what it says is reproducible across worms. As for activation, the swap-randomized contexts reproduce these trajectories. Inhibition thus provides a second, much coarser description of the odorants, which mostly signals that an odorant is present rather than which one.

%% Results: cross concentration
%% Part of main.tex, included with \input.

\subsection{Cross-concentration comparison}\label{sec:crossconc}

For activation, the accessible range of $\varphi$ contracts as concentration decreases, reflecting the lower response amplitudes produced by weaker stimuli: approximately $[0, 1.15]$ at $10^{-4}$, $[0, 0.80]$ at $10^{-5}$ and $[0, 0.58]$ at $10^{-6}$ (Fig.~\ref{fig:population}). Even at the most permissive threshold, weaker stimuli elicit fewer odorant--neuron relations, so the lower concentrations start further along the trajectory. Despite this compression, the sensorium follows the same informational path at the three concentrations, and this path departs from the random-context locus in the same way at every concentration. Diluting an odorant thus moves the sensorium through the same sequence of informational configurations as considering only the stronger responses to a more concentrated one: a weaker stimulus is represented like a stronger one whose weakest relations have been removed.

For inhibition, the accessible range of $\varphi$ is instead the same at the three concentrations, reaching about $-0.45$, because the strongest inhibitions are those of AWC, which is inhibited by almost every odorant with a similar strength at every concentration. The inhibitory trajectories also follow a common path (Additional file~1: Fig.~S25). AWC therefore provides a signal of odorant presence that does not depend on the strength of the stimulus, complementary to the excitatory description, which spans more of its range the more concentrated the stimulus.

%% Discussion
%% Part of main.tex, included with \input.
\section{Discussion}\label{sec:discussion}

How can a nervous system with only eleven pairs of chemosensory neurons represent a chemical environment far richer than its number of neurons? Imaging studies have described individually how these neurons respond to odorants and concentrations~\cite{yemini2021,lin2023}, but not how the relation between stimuli and neurons is organized as a whole. By analysing both sides of this relation at once and across all levels of activation, we find two complementary features of the \celegans{} sensory code. At each level of activation, the tuning of the sensory neurons produces a redundant, robust representation; across levels, the level of activation itself acts as an additional dimension of the code. These conclusions rest on CLasIC, which treats each concept lattice as an information channel, and on two kinds of baselines, which separate what the closure of FCA imposes from what the sensorium contributes and, within the latter, the roles of neuronal specificity, odorant sparseness and the specific pairing of odorants and neurons.

On both sides of the odorant--neuron relation, the informational structure of the sensorium is shaped mainly by the specificity of its neurons. In F\"oldi\'ak's terms~\cite{foldiak2009}, specificity dominates, sparseness refines the position of the odorants, and semantic explicitness adds structure at particular levels of activation. The individual trajectories recover the known division of the amphid neurons into broadly and narrowly tuned types~\cite{lin2023}, and the population analysis gives it a functional reading, with broadly tuned neurons acting as detectors and narrowly tuned ones as identifiers, consistent with hierarchical sparse coding in the chemosensory system~\cite{zaslaver2015}. This tuning makes the same combinations of neurons recur across odorants, so that the worm works with a much smaller vocabulary than a random population of the same density, and its representation is reproducible from one virtual worm to another, as the small overlooked and hallucinated information shows. This specificity is not arbitrary: it is set by the chemoreceptors that each neuron expresses~\cite{ferkey2021}, and it reflects a trade-off. With eleven neuron pairs, the worm has more than enough combinations to give each of the 23 odorants a distinct pattern at a single level of activation, but its sensory neurons are tuned in a way that renounces this combinatorial capacity in exchange for a redundant, and therefore robust, representation. What is lost in discrimination at each level is recovered through the graded nature of the responses, which adds a dimension that an all-or-none code would not have.

This third dimension, the level of activation, is what allows the worm to tell its odorants apart. No single level distinguishes all of them, but the distinctions change from one level to the next, so that each odorant is identified not by a single pattern of active neurons but by the sequence of groups to which it belongs across levels. For the 23 odorants of this panel, two lattices are already enough to resolve them all, for instance those at $\varphi\approx0.25$ and $0.454$, which bound, respectively, the first and the second window in which the population departs from the margin-preserving contexts. The chemical environment of the worm is, of course, far larger than this panel, and more levels may be needed to resolve it; the principle, however, does not depend on the size of the panel: the lattices can be understood as coexisting perception maps, each describing the odour environment at one level of activation, and their combination carries more distinctions than any of them alone. This complements the proposal that rich temporal dynamics enhance discrimination in the resource-limited chemosensory system of \celegans{}~\cite{bokman2024}: in both cases, the limited number of neurons is overcome by exploiting a dimension other than which neurons respond, response time in one case and response strength in the other. Whether downstream interneurons actually read the sensory code across levels of activation remains to be tested.

Entropy triangles and lattices play complementary roles in reaching these conclusions. The triangles summarize quantitatively the whole $\varphi$-sweep and, through the comparison with margin-preserving contexts, signal the thresholds at which the relation is organized beyond the specificity of the neurons and the sparseness of the odorants; the lattices show qualitative what this organization is. At $\varphi\approx0.311$, for instance, ASJ is introduced directly below AWA and ASH and gathers the repulsive odorants and the straight-chain alcohols, which explains why it shares more information with the other neurons than its specificity predicts; at $\varphi\approx0.58$, all the narrowly tuned neurons have joined AWC at the bottom concept, and the odorants are described only through the five broadly tuned neurons. The comparison also provides a criterion for selecting informative lattices, which has so far relied on visual inspection, on the shape of the number-of-concepts curves or on the robustness of the lattices to resampling~\cite{reyner2024concepts,reyner2026nn}. It recovered the lattices at $\varphi\approx0.15$ and $0.25$, previously selected from the number of concepts~\cite{reyner2026nn}, and added those at $\varphi\approx0.31$, $0.45$ and $0.58$. That the lattices singled out by this criterion are also those that, combined, resolve the complete panel supports its biological relevance.

The organization of excitatory responses is preserved across stimulus intensities. Dilution compresses the range of responses and changes which odorants each neuron responds to~\cite{lin2023,reyner2026nn}, but the sensorium follows the same informational path at the three concentrations: a weaker stimulus is represented like a stronger one whose weakest relations have been removed. The departure from a random population of the same density is present at every concentration and is largest at the highest one, where the contrast between broadly and narrowly tuned neurons is greatest. Inhibition is organized very differently. It is much sparser, it is built around AWC, which is inhibited by almost every odorant of the panel, and its accessible range and trajectories are the same at the three concentrations. Inhibition therefore provides a second, much coarser description, which signals the presence of an odorant rather than its identity and does not depend on stimulus intensity, in agreement with the odour-OFF physiology of AWC~\cite{chalasani2010,kato2014}. Excitation and inhibition thus play complementary roles: the former identifies the odorant across levels of activation, whereas the latter reports that some odorant is present.

The closure of FCA adds a further organizational principle. Odorants that share the same neuronal description at a given level are represented by the same concept and become indistinguishable, and implications between neurons restrict the combinations of activity that can occur. Closure therefore reduces the complexity of the sensory space without eliminating its relational structure, which can be related to the Gestalt principle of Pr\"agnanz, the tendency of perception to form the simplest and most coherent configuration compatible with the stimulus~\cite{wagemans2012}. The margin-preserving contexts show, however, that it is the tuning of the neurons, and not closure alone, that makes the vocabulary of the worm so small.

Beyond the biology of \celegans{}, these results illustrate what CLasIC brings to the analysis of graded relational data. First, it is interpretable and quantitative at once: the lattices keep the identity of every odorant and every neuron and make their relations explicit, without reducing or discarding any variable, and the entropy triangles turn this symbolic structure into normalized information measures that can be compared across thresholds, concentrations, response polarities and datasets of different size. Second, it works at several scales within a single framework: the same quantities describe each neuron, each odorant and the population, and both sides of the relation, the stimuli as a source and the neurons as a destination. Third, it does not require choosing a threshold but follows the whole range of response strengths, so that the level of activation, instead of being a preprocessing parameter, becomes an object of analysis; this is what revealed its role as an additional dimension of the sensory code. Fourth, it is calibrated: the random-context loci show what any concept lattice of a given size and density can produce, and the margin-preserving contexts turn the descriptive properties of distributed representations into testable hypotheses. Without these references, the low privative information of the odorants, the confinement of the single-context CMET to one edge, or the position of the trajectories relative to the vertices could have been mistaken for biological findings, when they are partly imposed by the closure and by the shape of the context. Finally, the triangles act as a map of the sweep that indicates where to look in the lattices, which becomes essential when each concentration yields more than a hundred lattices that cannot all be inspected by eye. None of these steps is specific to olfaction. CLasIC applies to any relation between two sets of identified entities with graded strength, such as stimulus--response panels in other sensory systems and organisms, gene expression across conditions, or ecological interaction networks, where entropy triangles have already been used~\cite{stock2020,stock2021}; in all of them, the question is not only which units respond, but how the global organization of the relation changes with its strength.

These results open several lines of future work. The present analysis summarizes each response by the mean activity around its largest deflection and averages left and right neurons; time-resolved extensions of \KFCAabb{} and CLasIC would make it possible to follow how the organization of the sensorium unfolds during the response, and to examine whether bilateral asymmetries add further structure. Each virtual worm combines traces from different animals, because the recordings do not identify the animal of origin; recordings that do would allow the variability between individuals to be separated from that between presentations, and the stereotypy observed here to be tested at the level of single animals. All the concepts of a lattice are treated here as equally likely, so the measures describe the structure of the representation; weighting the concepts by the strength of the responses that support them would extend the analysis to how often each part of that structure is used. The margin-preserving bands, computed threshold by threshold, could be complemented by tests over the whole sweep. Finally, the analysis relies on a single panel of individually presented odorants. Broader or naturalistic stimulus sets, such as the mixtures of natural odour landscapes, may elicit other specific relations, and would show which of the properties found here, such as the coexistence of broadly and narrowly tuned neurons and the use of the level of activation as an additional dimension, are general features of the \celegans{} sensorium.
\section{Conclusions}\label{sec:conclusions}

We introduced CLasIC, a framework that reads each concept lattice as an information channel between stimuli and neurons and follows it across all levels of activation. Combining the explicit relational structure of concept lattices with the quantitative balance of entropy triangles, and calibrating both against the limits imposed by the closure of FCA and against margin-preserving randomizations, CLasIC makes it possible to describe how a graded relation is organized, to measure how much information this organization stores and transmits, and to attribute each feature to the method, to the margins of the relation or to its specific pairings.

Applied to the \celegans{} olfactory sensorium, it shows that the informational structure is set mainly by the specificity of the sensory neurons. Their tuning trades the combinatorial capacity of eleven neuron pairs for a redundant, robust and reproducible representation, with a reduced vocabulary at each level of activation. The level of activation itself compensates for this redundancy, acting as an additional dimension of the code: no single level distinguishes all the odorants, but the distinctions change across levels, and in the panel studied here two lattices are enough to tell every odorant apart. This organization is preserved under dilution, whereas inhibition, organized around AWC, provides a coarser, concentration-independent signal of odorant presence. Beyond \celegans{}, CLasIC offers an interpretable, quantitative and calibrated way to study how any graded relation between identified entities reorganizes as its strength changes.

\backmatter

%% Abbreviations and Declarations (BMC)
%% Part of main.tex, included with \input.

\bmhead{Supplementary information}
\textbf{Additional file 1} (PDF). Supplementary information: reading guides for entropy triangles and concept lattices and list of odorants (Sections S1 and S2, Figs.~S1--S2, Tables~S1--S2); random-context loci of Bernoulli contexts of other sizes and shapes (Section S3, Figs.~S3--S5); individual trajectories of the remaining neurons and odorants, inhibitory odorant trajectories and their comparison with margin-preserving contexts (Sections S4 and S5, Figs.~S6--S23); and additional population material: the four triangles at $10^{-4}$, a detailed description of the lattices that bracket the windows of departure, and the inhibitory population trajectories (Section S6, Figs.~S24--S26).

\bmhead{Abbreviations}
CLasIC: Concept Lattices as Information Channels; SMET: Source Multivariate Entropy Triangle; CMET: Channel Multivariate Entropy Triangle; FCA: Formal Concept Analysis; IT: Information Theory; \KFCAabb: \KFCA; PCA: Principal Component Analysis

\section*{Declarations}

\bmhead{Ethics approval and consent to participate}
Not applicable. This study is a secondary analysis of previously published calcium-imaging recordings of \celegans{}, an invertebrate model organism, and involved no new experiments on animals or humans.

\bmhead{Consent for publication}
Not applicable.

\bmhead{Availability of data and materials}
The calcium-imaging data analysed in this study were published by Lin et al.~\cite{lin2023} and are available on Zenodo (\url{https://doi.org/10.5281/zenodo.7563053})~\cite{lin2023data}. The code that reproduces all analyses, including the random references, is publicly available at \url{https://github.com/emmareyner/entropytriangles_for_neuraldata}~\cite{reyner2026software}; the K-FCA implementation is available at \url{https://github.com/emmareyner/KFCA_for_neuraldata}~\cite{reyner2026kfcasoftware}.

\bmhead{Competing interests}
The authors declare that they have no competing interests.

\bmhead{Funding}
This work was funded by Grant PID2024-158251NB-C31 funded by MICIU/AEI/10.13039/501100011033 and by ``ERDF/EU''.

\bmhead{Authors' contributions}
Contributions following the CRediT taxonomy are listed in Table~\ref{tab:credit}. All authors read and approved the final manuscript.

\begin{table}[!htb]
\caption{Author contributions (CRediT). ERF: Emma Reyner-Fuentes; CPM: Carmen Pel\'aez-Moreno; FVA: Francisco J. Valverde-Albacete.}\label{tab:credit}
\centering\small
\begin{tabular}{@{}lccc@{}}
\toprule
Role & ERF & CPM & FVA\\
\midrule
Conceptualization & \cmark & \cmark & \cmark\\
Data curation & \cmark & & \\
Formal analysis & \cmark & & \cmark\\
Funding acquisition & & \cmark & \cmark\\
Investigation & \cmark & & \cmark\\
Methodology & \cmark & & \cmark\\
Project administration & & \cmark & \cmark\\
Resources & & \cmark & \cmark\\
Software & \cmark & & \cmark\\
Supervision & & \cmark & \cmark\\
Validation & \cmark & \cmark & \cmark\\
Visualization & \cmark & & \\
Writing -- original draft & \cmark & & \\
Writing -- review \& editing & \cmark & \cmark & \cmark\\
\botrule
\end{tabular}
\end{table}

\bmhead{Acknowledgements}
Not applicable.

%% Springer Nature/BMC policy: document the use of large language models
%% (other than for copy editing) in the Methods or Acknowledgements.
%% Review and adapt this statement before submission.
\bmhead{Use of generative AI}
Generative AI tools were used to assist in drafting and editing parts of the manuscript and in preparing code for publication. The authors reviewed and edited all content and take full responsibility for it.

\clearpage
\bibliography{references}

@book{dayan2005,
  author    = {Dayan, Peter and Abbott, Laurence F.},
  title     = {Theoretical Neuroscience: Computational and Mathematical Modeling of Neural Systems},
  publisher = {MIT Press},
  address   = {Cambridge, MA},
  year      = {2005}
}

@book{stone2018,
  author    = {Stone, James V.},
  title     = {Principles of Neural Information Theory: Computational Neuroscience and Metabolic Efficiency},
  publisher = {Sebtel Press},
  year      = {2018}
}

@article{foldiak2009,
  author  = {F{\"o}ldi{\'a}k, Peter},
  title   = {Neural Coding: Non-Local but Explicit and Conceptual},
  journal = {Current Biology},
  volume  = {19},
  number  = {19},
  pages   = {R904--R906},
  year    = {2009},
  doi     = {10.1016/j.cub.2009.08.020}
}

@article{yemini2021,
  author  = {Yemini, Eviatar and Lin, Albert and Nejatbakhsh, Amin and Varol, Erdem and Sun, Ruoxi and Mena, Gonzalo E. and others},
  title   = {{NeuroPAL}: A Multicolor Atlas for Whole-Brain Neuronal Identification in \textit{{C}. elegans}},
  journal = {Cell},
  volume  = {184},
  number  = {1},
  pages   = {272--288.e11},
  year    = {2021},
  doi     = {10.1016/j.cell.2020.12.012}
}

@article{lin2023,
  author  = {Lin, Albert and Qin, Shanshan and Casademunt, Helena and Wu, Min and Hung, Wesley and Cain, Gregory and others},
  title   = {Functional Imaging and Quantification of Multineuronal Olfactory Responses in \textit{{C}. elegans}},
  journal = {Science Advances},
  volume  = {9},
  number  = {9},
  pages   = {eade1249},
  year    = {2023},
  doi     = {10.1126/sciadv.ade1249}
}

@misc{lin2023data,
  author       = {Lin, Albert and Qin, Shanshan and Casademunt, Helena and others},
  title        = {{CElegans} Chemosensory Data / Compiled Neural Data},
  howpublished = {Zenodo},
  note         = {Dataset, 2023},
  year         = {2023},
  url          = {https://doi.org/10.5281/zenodo.7563053}
}

@article{zaslaver2015,
  author  = {Zaslaver, Alon and Liani, Idan and Shtangel, Oshrat and Ginzburg, Shira and Yee, Lisa and Sternberg, Paul W.},
  title   = {Hierarchical sparse coding in the sensory system of \textit{{C}aenorhabditis elegans}},
  journal = {Proceedings of the National Academy of Sciences},
  volume  = {112},
  number  = {4},
  pages   = {1185--1189},
  year    = {2015}
}

@article{gordus2015,
  author  = {Gordus, Andrew and Pokala, Navin and Levy, Sagi and Flavell, Steven W. and Bargmann, Cornelia I.},
  title   = {Feedback from network states generates variability in a probabilistic olfactory circuit},
  journal = {Cell},
  volume  = {161},
  number  = {2},
  pages   = {215--227},
  year    = {2015}
}

@incollection{bargmann2006,
  author    = {Bargmann, Cornelia I.},
  title     = {Chemosensation in \textit{{C}. elegans}},
  booktitle = {WormBook: The Online Review of \textit{{C}. elegans} Biology},
  publisher = {WormBook},
  year      = {2006},
  url       = {https://www.ncbi.nlm.nih.gov/books/NBK19746/}
}

@article{bokman2024,
  author  = {Bokman, Eduard and Pritz, Christian O. and Ruach, Rotem and Itskovits, Eyal and Sharvit, Hadar and Zaslaver, Alon},
  title   = {Intricate response dynamics enhances stimulus discrimination in the resource-limited \textit{{C}. elegans} chemosensory system},
  journal = {BMC Biology},
  volume  = {22},
  number  = {1},
  pages   = {173},
  year    = {2024},
  doi     = {10.1186/s12915-024-01977-z}
}

@article{kato2015,
  author  = {Kato, Saul and Kaplan, Harris S. and Schr{\"o}del, Tina and Skora, Susanne and Lindsay, Theodore H. and Yemini, Eviatar and others},
  title   = {Global brain dynamics embed the motor command sequence of \textit{{C}aenorhabditis elegans}},
  journal = {Cell},
  volume  = {163},
  number  = {3},
  pages   = {656--669},
  year    = {2015},
  doi     = {10.1016/j.cell.2015.09.034}
}

@incollection{wille1999,
  author    = {Wille, Rudolf},
  title     = {Conceptual Landscapes of Knowledge: A Pragmatic Paradigm for Knowledge Processing},
  booktitle = {Classification in the Information Age},
  editor    = {Gaul, Wolfgang and Locarek-Junge, Hermann},
  publisher = {Springer},
  address   = {Berlin, Heidelberg},
  year      = {1999},
  pages     = {344--356},
  doi       = {10.1007/978-3-642-60187-3_36}
}

@book{ganter1999,
  author    = {Ganter, Bernhard and Wille, Rudolf},
  title     = {Formal Concept Analysis: Mathematical Foundations},
  publisher = {Springer},
  address   = {Berlin, Heidelberg},
  year      = {1999},
  doi       = {10.1007/978-3-642-59830-2}
}

@article{endres2009,
  author  = {Endres, Dominik M. and F{\"o}ldi{\'a}k, Peter and Priss, Uta},
  title   = {An application of formal concept analysis to semantic neural decoding},
  journal = {Annals of Mathematics and Artificial Intelligence},
  volume  = {57},
  number  = {3--4},
  pages   = {233--248},
  year    = {2009},
  doi     = {10.1007/s10472-010-9196-8}
}

@inproceedings{endres2013,
  author    = {Endres, Dominik and Adam, Ruth and Noppeney, Uta and Giese, Martin A.},
  title     = {Connecting Brain and Mind with Formal Concept Analysis: A Data-Driven Semantic Investigation of the Explicit Coding Hypothesis},
  booktitle = {10th G{\"o}ttingen Meeting of the German Neuroscience Society},
  address   = {G{\"o}ttingen, Germany},
  year      = {2013},
  url       = {https://hdl.handle.net/21.11116/0000-0001-576A-7}
}

@inproceedings{endres2008,
  author    = {Endres, Dominik and F{\"o}ldi{\'a}k, Peter},
  title     = {Interpreting the Neural Code with Formal Concept Analysis},
  booktitle = {Advances in Neural Information Processing Systems 21 (NIPS 2008)},
  year      = {2008},
  url       = {http://dblp.org/rec/conf/nips/EndresF08}
}

@article{belohlavek1999,
  author  = {B{\v{e}}lohl{\'a}vek, Radim},
  title   = {Fuzzy {G}alois connections},
  journal = {Mathematical Logic Quarterly},
  volume  = {45},
  number  = {4},
  pages   = {497--504},
  year    = {1999}
}

@article{burusco1994,
  author  = {Burusco Juandeaburre, Ana and Fuentes-Gonz{\'a}lez, Ram{\'o}n},
  title   = {The study of the {L}-fuzzy concept lattice},
  journal = {Mathware \& Soft Computing},
  volume  = {1},
  number  = {3},
  pages   = {209--218},
  year    = {1994}
}

@inproceedings{valverde2006,
  author    = {Valverde-Albacete, Francisco J. and Pel{\'a}ez-Moreno, Carmen},
  title     = {Towards a generalisation of Formal Concept Analysis for data mining purposes},
  booktitle = {Formal Concept Analysis: 4th International Conference, ICFCA 2006},
  publisher = {Springer},
  year      = {2006},
  pages     = {161--176}
}

@article{valverde2016,
  author  = {Valverde-Albacete, Francisco J. and Gonz{\'a}lez-Calabozo, Jos{\'e} M. and Pe{\~n}as, Anselmo and Pel{\'a}ez-Moreno, Carmen},
  title   = {Supporting scientific knowledge discovery with extended, generalized Formal Concept Analysis},
  journal = {Expert Systems with Applications},
  volume  = {44},
  pages   = {198--216},
  year    = {2016},
  doi     = {10.1016/j.eswa.2015.09.022}
}

@article{valverde2018kfca,
  author  = {Valverde-Albacete, Francisco J. and Pel{\'a}ez-Moreno, Carmen},
  title   = {K-Formal Concept Analysis as linear algebra over idempotent semifields},
  journal = {Information Sciences},
  volume  = {467},
  pages   = {579--603},
  year    = {2018},
  doi     = {10.1016/j.ins.2018.07.067}
}

@article{shannon1948,
  author  = {Shannon, Claude E.},
  title   = {A Mathematical Theory of Communication},
  journal = {The Bell System Technical Journal},
  volume  = {27},
  number  = {3},
  pages   = {379--423},
  year    = {1948},
  doi     = {10.1002/j.1538-7305.1948.tb00917.x}
}

@article{valverde2010,
  author  = {Valverde-Albacete, Francisco J. and Pel{\'a}ez-Moreno, Carmen},
  title   = {Two information-theoretic tools to assess the performance of multi-class classifiers},
  journal = {Pattern Recognition Letters},
  volume  = {31},
  number  = {12},
  pages   = {1665--1671},
  year    = {2010}
}

@article{valverde2017,
  author  = {Valverde-Albacete, Francisco J. and Pel{\'a}ez-Moreno, Carmen},
  title   = {The evaluation of data sources using multivariate entropy tools},
  journal = {Expert Systems with Applications},
  volume  = {78},
  pages   = {145--157},
  year    = {2017},
  doi     = {10.1016/j.eswa.2017.02.010}
}

@article{valverde2018cmet,
  author  = {Valverde-Albacete, Francisco J. and Pel{\'a}ez-Moreno, Carmen},
  title   = {Assessing Information Transmission in Data Transformations with the Channel Multivariate Entropy Triangle},
  journal = {Entropy},
  volume  = {20},
  number  = {7},
  pages   = {498},
  year    = {2018},
  doi     = {10.3390/e20070498}
}

@article{valverde2020tkde,
  author  = {Valverde-Albacete, Francisco J. and Pel{\'a}ez-Moreno, Carmen},
  title   = {A Framework for Supervised Classification Performance Analysis with Information-Theoretic Methods},
  journal = {IEEE Transactions on Knowledge and Data Engineering},
  volume  = {32},
  number  = {11},
  pages   = {2075--2087},
  year    = {2020},
  doi     = {10.1109/TKDE.2019.2915643}
}

@book{garcez2009,
  author    = {d'Avila Garcez, Artur S. and Lamb, Lu{\'i}s C. and Gabbay, Dov M.},
  title     = {Neural-Symbolic Cognitive Reasoning},
  publisher = {Springer},
  year      = {2009}
}

@inproceedings{reyner2024concepts,
  author    = {Reyner-Fuentes, Emma and Pel{\'a}ez-Moreno, Carmen and Valverde-Albacete, Francisco J.},
  title     = {Discovering the Structure of Odorants in \textit{{C}aenorhabditis elegans} using Formal Concept Analysis},
  booktitle = {International Joint Conference on Conceptual Knowledge Structures (CONCEPTS 2024)},
  publisher = {Springer},
  address   = {Cham},
  year      = {2024},
  pages     = {254--269},
  doi       = {10.1007/978-3-031-67868-4_17}
}

@inproceedings{reyner2025ijcnn,
  author    = {Reyner-Fuentes, Emma and Pel{\'a}ez-Moreno, Carmen and Valverde-Albacete, Francisco J.},
  title     = {Decoding Brain Function: Mapping the Conceptual Structure of \textit{{C}. elegans}' Sensorium},
  booktitle = {2025 International Joint Conference on Neural Networks (IJCNN)},
  publisher = {IEEE},
  year      = {2025},
  pages     = {1--8},
  doi       = {10.1109/IJCNN64981.2025.11227311}
}

@inproceedings{reyner2025concepts,
  author    = {Reyner-Fuentes, Emma and Pel{\'a}ez-Moreno, Carmen and Valverde-Albacete, Francisco J.},
  title     = {Qualitative and Quantitative Analyses of \textit{{C}. elegans}' Perception with Concept Lattices as Information Channels},
  booktitle = {Conceptual Knowledge Structures: Second International Joint Conference, CONCEPTS 2025},
  series    = {Lecture Notes in Computer Science},
  publisher = {Springer},
  address   = {Cham},
  year      = {2025},
  pages     = {264--280},
  doi       = {10.1007/978-3-032-03364-2_17}
}

@inproceedings{reyner2026concepts,
  author    = {Reyner-Fuentes, Emma and Pel{\'a}ez-Moreno, Carmen and Valverde-Albacete, Francisco J.},
  title     = {On the Limits of Information Transmission in Concept Lattices},
  booktitle = {Conceptual Knowledge Structures: Third International Joint Conference, CONCEPTS 2026},
  series    = {Lecture Notes in Computer Science},
  publisher = {Springer},
  address   = {Cham},
  year      = {2026},
  pages     = {192--209},
  doi       = {10.1007/978-3-032-34742-8_13}
}

@article{reyner2026nn,
  author  = {Reyner-Fuentes, Emma and Pel{\'a}ez-Moreno, Carmen and Valverde-Albacete, Francisco J.},
  title   = {Lattice representations suggest novel organizing principles for odorant and neural spaces},
  journal = {Neural Networks},
  volume  = {205},
  pages   = {109471},
  year    = {2026},
  doi     = {10.1016/j.neunet.2026.109471}
}

@misc{reyner2026software,
  author       = {Reyner-Fuentes, Emma and Valverde-Albacete, Francisco J.},
  title        = {entropytriangles\_for\_neuraldata: Entropy triangles and {CLasIC} for neural data},
  howpublished = {GitHub},
  note         = {Software, 2026},
  year         = {2026},
  url          = {https://github.com/emmareyner/entropytriangles_for_neuraldata}
}

@misc{reyner2026kfcasoftware,
  author       = {Reyner-Fuentes, Emma and Pel{\'a}ez-Moreno, Carmen},
  title        = {{KFCA\_for\_neuraldata}: K-Formal Concept Analysis for graded neural responses},
  howpublished = {GitHub},
  note         = {Software, 2026},
  year         = {2026},
  url          = {https://github.com/emmareyner/KFCA_for_neuraldata}
}

@article{wagemans2012,
  author  = {Wagemans, Johan and Feldman, Jacob and Gepshtein, Sergei and Kimchi, Ruth and Pomerantz, James R. and van der Helm, Peter A. and others},
  title   = {A Century of {G}estalt Psychology in Visual Perception: {II}. Conceptual and Theoretical Foundations},
  journal = {Psychological Bulletin},
  volume  = {138},
  number  = {6},
  pages   = {1218--1252},
  year    = {2012},
  doi     = {10.1037/a0029334}
}

@article{stock2020,
  author  = {Stock, Michiel and Piot, Niels and Vanbesien, Sarah and Vaissi{\`e}re, Bernard and Coiffait-Gombault, Cl{'e}mentine and Smagghe, Guy and others},
  title   = {Information Content in Pollination Network Reveals Missing Interactions},
  journal = {Ecological Modelling},
  volume  = {431},
  pages   = {109161},
  year    = {2020},
  doi     = {10.1016/j.ecolmodel.2020.109161}
}

@article{stock2021,
  author  = {Stock, Michiel and Hoebeke, Laura and De Baets, Bernard},
  title   = {Disentangling the Information in Species Interaction Networks},
  journal = {Entropy},
  volume  = {23},
  number  = {6},
  pages   = {703},
  year    = {2021},
  doi     = {10.3390/e23060703}
}

@inproceedings{ganter2010,
  author    = {Ganter, Bernhard},
  title     = {Two Basic Algorithms in Concept Analysis},
  booktitle = {Formal Concept Analysis: 8th International Conference, ICFCA 2010},
  series    = {Lecture Notes in Computer Science},
  volume    = {5986},
  publisher = {Springer},
  address   = {Berlin, Heidelberg},
  year      = {2010},
  pages     = {312--340},
  doi       = {10.1007/978-3-642-11928-6_22}
}

@article{gionis2007,
  author  = {Gionis, Aristides and Mannila, Heikki and Mielik{\"a}inen, Taneli and Tsaparas, Panayiotis},
  title   = {Assessing data mining results via swap randomization},
  journal = {ACM Transactions on Knowledge Discovery from Data},
  volume  = {1},
  number  = {3},
  pages   = {14},
  year    = {2007},
  doi     = {10.1145/1297332.1297338}
}

@article{ryser1957,
  author  = {Ryser, Herbert J.},
  title   = {Combinatorial properties of matrices of zeros and ones},
  journal = {Canadian Journal of Mathematics},
  volume  = {9},
  pages   = {371--377},
  year    = {1957},
  doi     = {10.4153/CJM-1957-044-3}
}

@article{strona2014,
  author  = {Strona, Giovanni and Nappo, Domenico and Boccacci, Francesco and Fattorini, Simone and San-Miguel-Ayanz, Jes{\'u}s},
  title   = {A fast and unbiased procedure to randomize ecological binary matrices with fixed row and column totals},
  journal = {Nature Communications},
  volume  = {5},
  pages   = {4114},
  year    = {2014},
  doi     = {10.1038/ncomms5114}
}

@article{carstens2015,
  author  = {Carstens, Corrie Jacobien},
  title   = {Proof of uniform sampling of binary matrices with fixed row sums and column sums for the fast Curveball algorithm},
  journal = {Physical Review E},
  volume  = {91},
  number  = {4},
  pages   = {042812},
  year    = {2015},
  doi     = {10.1103/PhysRevE.91.042812}
}

@article{ferkey2021,
  author  = {Ferkey, Denise M. and Sengupta, Piali and L'Etoile, Noelle D.},
  title   = {Chemosensory signal transduction in \textit{{C}aenorhabditis elegans}},
  journal = {Genetics},
  volume  = {217},
  number  = {3},
  pages   = {iyab004},
  year    = {2021},
  doi     = {10.1093/genetics/iyab004}
}

@article{chalasani2010,
  author  = {Chalasani, Sreekanth H. and Kato, Saul and Albrecht, Dirk R. and Nakagawa, Takao and Abbott, L. F. and Bargmann, Cornelia I.},
  title   = {Neuropeptide feedback modifies odor-evoked dynamics in \textit{{C}aenorhabditis elegans} olfactory neurons},
  journal = {Nature Neuroscience},
  volume  = {13},
  number  = {5},
  pages   = {615--621},
  year    = {2010},
  doi     = {10.1038/nn.2526}
}

@article{kato2014,
  author  = {Kato, Saul and Xu, Yifan and Cho, Christine E. and Abbott, L. F. and Bargmann, Cornelia I.},
  title   = {Temporal responses of \textit{{C}. elegans} chemosensory neurons are preserved in behavioral dynamics},
  journal = {Neuron},
  volume  = {81},
  number  = {3},
  pages   = {616--628},
  year    = {2014},
  doi     = {10.1016/j.neuron.2013.11.020}
}

@article{he2026,
  author  = {He, H. and others},
  title   = {Synaptic and neural pathway redundancy enables the robustness of a sensory-motor reflex and promotes predation escape in \textit{{C}aenorhabditis elegans}},
  journal = {Proceedings of the National Academy of Sciences},
  volume  = {123},
  number  = {22},
  pages   = {e2531407123},
  year    = {2026},
  doi     = {10.1073/pnas.2531407123}
}

@article{taniguchi2014,
  author  = {Taniguchi, Gun and Uozumi, Takayuki and Kiriyama, Keisuke and Kamizaki, Tomoko and Hirotsu, Takaaki},
  title   = {Screening of odor-receptor pairs in \textit{{C}aenorhabditis elegans} reveals different receptors for high and low odor concentrations},
  journal = {Science Signaling},
  volume  = {7},
  number  = {323},
  pages   = {ra39},
  year    = {2014},
  doi     = {10.1126/scisignal.2005136}
}

@article{yoshida2012,
  author  = {Yoshida, K. and others},
  title   = {Odour concentration-dependent olfactory preference change in \textit{{C}. elegans}},
  journal = {Nature Communications},
  volume  = {3},
  pages   = {739},
  year    = {2012},
  doi     = {10.1038/ncomms1750}
}

@article{izquierdo2015,
  author  = {Izquierdo, Eduardo J. and Williams, Paul L. and Beer, Randall D.},
  title   = {Information flow through a model of the \textit{{C}. elegans} klinotaxis circuit},
  journal = {PLoS ONE},
  volume  = {10},
  number  = {10},
  pages   = {e0140397},
  year    = {2015},
  doi     = {10.1371/journal.pone.0140397}
}

@article{chang2023,
  author  = {Chang, Andrew S. and Wirak, Gregory S. and Li, Dong and Gabel, Christopher V. and Connor, Christopher W.},
  title   = {Measures of information content during anesthesia and emergence in the \textit{{C}aenorhabditis elegans} nervous system},
  journal = {Anesthesiology},
  volume  = {139},
  number  = {1},
  pages   = {49--62},
  year    = {2023},
  doi     = {10.1097/ALN.0000000000004579}
}

@article{how2021,
  author  = {How, Javier J. and Navlakha, Saket and Chalasani, Sreekanth H.},
  title   = {Neural network features distinguish chemosensory stimuli in \textit{{C}aenorhabditis elegans}},
  journal = {PLoS Computational Biology},
  volume  = {17}, number = {11}, pages = {e1009591}, year = {2021},
  doi     = {10.1371/journal.pcbi.1009591}
}

@misc{mcinnes2018umap,
  author       = {McInnes, Leland and Healy, John and Melville, James},
  title        = {{UMAP}: Uniform Manifold Approximation and Projection for Dimension Reduction},
  howpublished = {arXiv preprint arXiv:1802.03426},
  year         = {2018},
  url          = {https://arxiv.org/abs/1802.03426}
}

@article{larsch2013,
  author  = {Larsch, Johannes and Ventimiglia, Donovan and Bargmann, Cornelia I. and Albrecht, Dirk R.},
  title   = {High-throughput imaging of neuronal activity in \textit{{C}aenorhabditis elegans}},
  journal = {Proceedings of the National Academy of Sciences},
  volume  = {110}, number = {45}, pages = {E4266--E4273}, year = {2013},
  doi     = {10.1073/pnas.1318325110}
}

@article{schneidman2003,
  author  = {Schneidman, Elad and Bialek, William and Berry, Michael J., II},
  title   = {Synergy, redundancy, and independence in population codes},
  journal = {Journal of Neuroscience},
  volume  = {23}, number = {37}, pages = {11539--11553}, year = {2003},
  doi     = {10.1523/JNEUROSCI.23-37-11539.2003}
}

@misc{williams2010,
  author       = {Williams, Paul L. and Beer, Randall D.},
  title        = {Nonnegative Decomposition of Multivariate Information},
  howpublished = {arXiv preprint arXiv:1004.2515},
  year         = {2010},
  url          = {https://arxiv.org/abs/1004.2515}
}

@article{rosas2019,
  author  = {Rosas, Fernando E. and Mediano, Pedro A. M. and Gastpar, Michael and Jensen, Henrik J.},
  title   = {Quantifying high-order interdependencies via multivariate extensions of the mutual information},
  journal = {Physical Review E},
  volume  = {100}, number = {3}, pages = {032305}, year = {2019},
  doi     = {10.1103/PhysRevE.100.032305}
}

@article{timme2018,
  author  = {Timme, Nicholas M. and Lapish, Christopher},
  title   = {A Tutorial for Information Theory in Neuroscience},
  journal = {eNeuro},
  volume  = {5}, number = {3}, pages = {ENEURO.0052-18.2018}, year = {2018},
  doi     = {10.1523/ENEURO.0052-18.2018}
}

@article{panzeri2022,
  author  = {Panzeri, Stefano and Moroni, Monica and Safaai, Houman and Harvey, Christopher D.},
  title   = {The structures and functions of correlations in neural population codes},
  journal = {Nature Reviews Neuroscience},
  volume  = {23}, number = {9}, pages = {551--567}, year = {2022},
  doi     = {10.1038/s41583-022-00606-4}
}

@article{luppi2024,
  author  = {Luppi, Andrea I. and Rosas, Fernando E. and Mediano, Pedro A. M. and Menon, David K. and Stamatakis, Emmanuel A.},
  title   = {Information decomposition and the informational architecture of the brain},
  journal = {Trends in Cognitive Sciences},
  volume  = {28}, number = {4}, pages = {352--368}, year = {2024}
}

@article{luppi2022,
  author  = {Luppi, Andrea I. and Mediano, Pedro A. M. and Rosas, Fernando E. and Holland, Negin and Fryer, Tim D. and O'Brien, John T. and Rowe, James B. and Menon, David K. and Bor, Daniel and Stamatakis, Emmanuel A.},
  title   = {A synergistic core for human brain evolution and cognition},
  journal = {Nature Neuroscience},
  volume  = {25}, number = {6}, pages = {771--782}, year = {2022},
  doi     = {10.1038/s41593-022-01070-0}
}

@article{newman2022,
  author  = {Newman, Ehren L. and Varley, Thomas F. and Parakkattu, Vibin K. and Sherrill, Samantha P. and Beggs, John M.},
  title   = {Revealing the Dynamics of Neural Information Processing with Multivariate Information Decomposition},
  journal = {Entropy},
  volume  = {24}, number = {7}, pages = {930}, year = {2022},
  doi     = {10.3390/e24070930}
}

@article{diana2017,
  author  = {Diana, Giovanni and Patel, Dhaval S. and Entchev, Eugeni V. and Zhan, Mei and Lu, Hang and Ch'ng, QueeLim},
  title   = {Genetic control of encoding strategy in a food-sensing neural circuit},
  journal = {eLife},
  volume  = {6}, pages = {e24040}, year = {2017},
  doi     = {10.7554/eLife.24040}
}

\end{document}